\documentclass[nofootinbib,amsmath,amssymb,aps,twocolumn,prd,preprintnumbers,superscriptaddress]{revtex4}
\usepackage{graphicx} 
\usepackage{dcolumn} 
\usepackage{bm} 
\usepackage{xcolor} 
\usepackage[colorlinks=true,linktoc=all]{hyperref} 
\usepackage{mathtools}
\usepackage{mathrsfs}
\usepackage{cancel}

\newcommand\dd{\mathrm{d}}
\newcommand\mM{\mathcal{M}}
\newcommand\mS{\mathcal{S}}

\begin{document}
\preprint{IPARCOS-UCM-26-061}

\title{Cosmological perturbations in TDiff gravity}

\author{Antonio G. Bello-Morales}
\email{antgon12@ucm.es}
\address{Departamento de F\'isica Te\'orica and Instituto de F\'isica de Part\'iculas y del Cosmos (IPARCOS-UCM),
Universidad Complutense de Madrid, 28040 Madrid, Spain}

\author{Jose Beltr{\'a}n Jim{\'e}nez}
\email{jose.beltran@usal.es}
\affiliation{Departamento de Física Fundamental and IUFFyM, Universidad de Salamanca, E-37008 Salamanca, Spain}

\author{Antonio L. Maroto}
\email{maroto@ucm.es}
\address{Departamento de F\'isica Te\'orica and Instituto de F\'isica de Part\'iculas y del Cosmos (IPARCOS-UCM),
Universidad Complutense de Madrid, 28040 Madrid, Spain}



\begin{abstract}
We develop the cosmological perturbation theory for gravity theories invariant under transverse diffeomorphisms (TDiff). While propagating an additional scalar graviton, this class of theories recovers General Relativity (GR) in the weak-field limit. At the background level, the new scalar mode exhibits a tracker regime that mimics the dominant cosmic fluid. In this regime, perturbations comprise four modes: two adiabatic and two isocurvature, with the latter driven by the TDiff scalar degree of freedom. We determine the evolution of these perturbations across cosmological eras, focusing on their sub- and super-Hubble behavior. Notably, the new mode suppresses dark matter clustering on sub-Hubble scales. Inflationary perturbations are analyzed via a quadratic action featuring two Mukhanov-Sasaki variables. The resulting primordial spectra in both the GR limit and the tracker regime recover standard GR predictions at leading order in the slow-roll approximation.

\end{abstract}


\maketitle

\section{Introduction}

Although the invariance under diffeomorphisms (Diff) is one of the cornerstones of General Relativity \cite{Weinberg:1972kfs},
in recent years the interest in gravity theories that break Diff invariance has grown mainly motivated by their potential implications for the dark sector of cosmology. Diff symmetry breaking can affect both the coupling of matter to gravity but also the gravity sector itself, modifying the number of propagating degrees of freedom of the theory. In the first case, the modified couplings change the way in which
matter gravitates \cite{Alvarez:2007nn}, opening up a complete new field with ample phenomenological implications.
A particularly simple case corresponds to a symmetry breaking pattern in which the new couplings break Diff symmetry to the subgroup of transverse diffeomorphisms (TDiff) which correspond to coordinate transformations that preserve the space-time volume \cite{vanderBij:1981ym,Alvarez:2006uu}. In this case,  it was shown 
in \cite{Maroto:2023toq,Jaramillo-Garrido:2024tdv} that the simplest scalar field models with purely kinetic terms can provide an exact field 
theory description of irrotational cold dark matter on any background geometry. As a matter of fact, in \cite{deCruzPerez:2025ytd}
it was also shown that TDiff models can provide a unified description of the entire  $\Lambda$CDM  dark sector with a single scalar field without the inclusion of any potential term. This result contrasts with the limitations
of single field Diff theories which can only provide approximate descriptions of $\Lambda$CDM \cite{Scherrer:2004au}.
TDiff theories have also been shown \cite{BeltranJimenez:2025puw} to provide a simple framework for the construction of 
$k$-essence models and also for the generation of mimetic theories \cite{Lim:2010yk,Sebastiani:2016ras} in which the constraints on the kinetic terms naturally 
arise from the symmetry breaking. Other results for TDiff models in the matter sector have been explored in \cite{Alvarez:2009ga,Jaramillo-Garrido:2023cor,Alonso-Lopez:2023hkx,Maroto:2024mkx,Maroto:2024roe,Tessainer:2024ewm,Maroto:2025bxy,Maroto:2025wtg,Maroto:2026ara,deCruzPerez:2026rvn}.    

But, as mentioned above, Diff breaking can also affect the gravity sector. As a matter of fact,
 gravity theories with broken diffeomorphisms can be traced back to Einstein himself \cite{Einstein:1919gv}, who proposed 
unimodular gravity a few years after GR was published. In unimodular gravity \cite{Unruh:1988in,Alvarez:2005iy,Ellis:2010uc,Carballo-Rubio:2022ofy}, the metric determinant is considered as a fixed non-dynamical field so that the symmetry is reduced to TDiff.
Despite this fact, it can be seen that the theory propagates the same number of degrees of freedom as
GR with the same equations of motion, the only difference is the appearance of the cosmological constant as an integration constant \cite{Henneaux:1989zc,Kuchar:1991xd}. However, apart from unimodular gravity, other consistent TDiff theories have been proposed in recent years. A particularly interesting case is the theory explored in 
\cite{Bello-Morales:2023btf} (see also \cite{Alvarez:2006uu,Anber:2009qp,Pirogov:2014lda,Barcelo:2017tes,bello2024class}). There it was shown that, if we relax the Diff invariance condition,   it is possible 
to construct a stable theory with two metric derivatives and no ghost modes which reduces to GR in the weak field limit and does not alter the PPN parameters. The theory propagates an additional
TDiff scalar graviton, in addition to the standard spin 2 gravitons, which is decoupled from the 
matter sources. This theory thus provides an alternative to GR that is indistinguishable in local gravity experiments but can exhibit distinctive behavior on cosmological scales. The analysis performed in \cite{Bello-Morales:2023btf} showed that 
if the extra scalar degree of freedom is initially
not excited, the model recovers the standard $\Lambda$CDM cosmology. However, once the extra mode is produced, it can affect the cosmological evolution. Thus  when the new contribution is small with
respect to the ordinary background energy densities, the effective energy 
density of the TDiff mode behaves  as a cosmological constant, i.e.
it freezes in the early universe and eventually starts tracking the 
dominant component at later times. The theory is controlled by a 
single additional parameter, corresponding to the relative size 
of the gravitational coupling constants of the new term compared to the Newton
constant. The analysis performed in \cite{Bello-Morales:2023btf} was limited to the background evolution and 
the aim of the present work is precisely to explore the 
behaviour of the cosmological perturbations in this model.
Cosmological perturbations have previously been considered in the context of unimodular gravity in \cite{Gao:2014nia}, although their formalism is different from the approach presented in this work.

The paper is organized as follows: in Section II  we make a brief introduction to TDiff gravity,  presenting the different forms of writing our model action, its symmetries and their implications.
In Section III, we summarize the main results on the cosmological background evolution. Section IV re-examines the previous background results from the perspective of minisuperspace analysis. Section V is 
devoted to the theory of cosmological perturbations in TDiff theories, where we introduce
the new gauge-invariant metric potentials and the TDiff Mukhanov-Sasaki variables. In Section VI,
we obtain the perturbed Einstein equations and in Section VII we obtain the corresponding solutions
in different cosmological eras, paying special attention to their behaviour on sub-Hubble and 
super-Hubble scales. Section VIII is devoted to the generation of perturbations during slow-roll
inflation. We obtain the quadratic action for the two Mukhanov-Sasaki variables and 
obtain their corresponding primordial spectra both in the GR limit in which the new mode
is not excited in the background and in the tracker regime we mentioned above. Finally in Section IX we include the main conclusions of the work.


\section{TDiff gravity}

Let us consider the following gravitational action \cite{Bello-Morales:2023btf} 
\begin{align}
S&= S_G+S_M \nonumber \\
&= \frac{1}{2\kappa}\int \dd^4x \sqrt{g}\left(\;-R+  \frac{a_5}{4} g^{\mu \nu}(\partial_\mu \ln{g}) (\partial_\nu \ln{g})\right)\nonumber \\
&-\int \dd^4x \sqrt{g} \;\mathcal{L}_{m} , 
\label{Tdiff_action}
\end{align}
where $g = |\text{det} (g_{\mu \nu})|$ and $a_5$ is a dimensionless parameter\footnote[1]{The metric signature is  $(+,-,-,-)$, the definition of  the Riemann tensor is $R^{\rho}_{\;\;\sigma\mu\nu}=\partial_\mu\Gamma^\rho_{\nu\sigma}-\partial_\nu\Gamma^\rho_{\mu\sigma}+\Gamma^\rho_{\mu\lambda}\Gamma^\lambda_{\nu\sigma}-\Gamma^\rho_{\nu\lambda}\Gamma^\lambda_{\mu\sigma}$ and $\kappa = 8\pi G$ }. The action is quadratic  in metric derivatives, but  because of the presence of the extra term proportional to $a_5$, the gravitational part of the action $S_G$ breaks the Diff symmetry down to the TDiff subgroup. Notice that the matter sector $S_M$ is assumed Diff invariant. 
This action is globally Poincaré invariant (as a matter of fact it exhibits a global IGL$(4,\mathbb{R})$ invariance).
However, unlike GR, apart from the spin-2 graviton, the theory  propagates an extra scalar graviton mode which is  decoupled from the conserved Diff sources in $S_M$. 
Interestingly, this theory is indistinguishable from GR at linearized and PPN levels and is free from ghosts and other instabilities for $a_5>0$ \cite{Bello-Morales:2023btf}. This theory is also naturally realised in the framework of symmetric teleparallelism \cite{bello2024class}.  Notice however that the presence of the new scalar mode can modify the dynamics at non-linear levels. In particular, as shown in \cite{Bello-Morales:2023btf}, the 
cosmological evolution contains additional solutions compared to 
standard GR. 

Varying the action with respect to the metric tensor we obtain the corresponding Einstein equations which read \cite{Bello-Morales:2023btf}
\begin{equation}
    G_{\mu \nu} + a_5 \mathcal{M}_{\mu \nu} = \kappa T_{\mu \nu} ,
    \label{Einstein}
\end{equation}
where 
\begin{align}
    T^{\mu \nu}= -\frac{2}{\sqrt{g}}\frac{\delta S_M}{\delta g_{\mu\nu}} ,
\end{align}
is a Diff tensor 
and $\mathcal{M}_{\mu \nu}$ is a TDiff tensor given by 
\begin{align}
    \mathcal{M}_{\mu \nu} = &\frac{1}{8}(\partial_\alpha \ln{g})(\partial_\beta \ln{g})( g_{\mu \nu}g^{\alpha \beta} - 2g^\alpha_{\phantom{a}\mu}g^\beta_{\phantom{a}\nu} ) \nonumber \\ - &\frac{1}{2}g_{\mu \nu}\Box \ln{g} , \label{M}
\end{align}
where we have introduced the TDiff D'Alembertian acting on TDiff scalars which takes the usual form acting on a TDiff test function $f$
\begin{align}
   \Box f=\frac{1}{\sqrt{g}}\partial_\mu(g^{\mu\nu}\sqrt{g}\partial_\nu f).
   \label{eq:DefBox}
\end{align} 
Since the theory  does not have the full Diff gauge invariance, we do not have the usual Bianchi identities, but only the reduced Bianchi identities corresponding to the TDiff subgroup that we will derive below. We can however exploit the fact that the Einstein-Hilbert term and the matter sector both preserve the full Diff gauge symmetry so that they still satisfy the usual Bianchi identities associated to Diffs. This is responsible for the identity $\nabla_\mu G^{\mu\nu}\equiv0$ as well as the corresponding Bianchi identity for the matter sector $\nabla_\mu T^\mu{}_\nu-\mathcal{D}_\nu\Psi \tfrac{\delta\mS_{M}}{\delta \Psi}\equiv0$, where $\Psi$ denotes the considered matter fields and $\mathcal{D}_\nu$ is some derivative operator. Thus, from the usual Bianchi identities and the gravitational equations \eqref{Einstein}, we obtain that $\mM^{\mu\nu}$ must satisfy the following constraint:
\begin{align}
\nabla_\mu \mathcal{M}^{\mu\nu}=0.
\end{align}
Notice that here $\nabla_\mu$ is a TDiff covariant derivative, that acts on tensor densities as the usual covariant derivative. This conservation equation, in turn, translates into 
\begin{align}
    \nabla_\mu \mathcal{M}^\mu_{\phantom{a} \nu} = - \frac{1}{2\sqrt{g}} \partial_\nu \left( \sqrt{g} \Box\ln{g} \right) = 0 .
    \label{eq:divM}
\end{align}
Thus we see that the model contains a constant of motion $\lambda_0$  which for later convenience we define as
\begin{align}
    \lambda_0 = \frac{a_5}{\kappa}\sqrt{g} \Box\ln{g}. 
    \label{constrain}
\end{align}
Using the definition \eqref{eq:DefBox}, we can write this expression as
\begin{align}
    \lambda_0 = \frac{a_5}{\kappa}\partial_\mu\Big(\sqrt{g}g^{\mu\nu}\partial_\nu\ln{g}\Big), 
    \label{constrain2}
\end{align}
that explicitly shows how the constant of motion is in turn the divergence of a current.

The obtained conserved quantity $\lambda_0$ can be derived from the symmetries of the action \eqref{Tdiff_action}. This was already shown in \cite{bello2024class} by exploiting the restoration of full Diffs with some Stueckelberg fields and the expression \eqref{constrain2} is a direct consequence of the Stueckelberg fields equations. Here, we will rederive it without introducing Stueckelberg fields and working with the action \eqref{Tdiff_action} directly to show that, in this formulation, the existence of the conserved charge $\lambda_0$ can be related to the TDiff symmetry.  To show how this comes about, we perform a general diffeomorphism parametrized by $\xi^\nu$, so that a general  TDiff invariant action $S$ changes as
\begin{align}
    \delta_\xi S=&\int\dd^4x\frac{\delta S}{\delta g^{\mu\nu}}\delta_\xi g^{\mu\nu}
    =\int\dd^4x\sqrt{g}\, J_{\mu\nu}\nabla^\mu\xi^\nu \nonumber \\
    =& -\int\dd^4x\sqrt{g}\, (\nabla^\mu J_{\mu\nu})\xi^\nu 
    ,
\end{align}
where we have defined the TDiff tensor
\begin{align}
    J_{\mu\nu}= -\frac{2}{\sqrt{g}}\frac{\delta S}{\delta g^{\mu\nu}} \;,\label{J}
\end{align} 
and in the last step we have dropped all the generated boundary terms because we will assume that the gauge parameter (and all its necessary derivatives) vanish on the boundary. Now we use that a TDiff transformation constrains the gauge parameter $\xi^\mu$ to satisfy $\partial_\mu \xi^\mu=0$ and this means that we can express it, at least locally, as $\xi^{\nu}=\partial_\lambda\xi^{[\lambda\nu]}$ for some antisymmetric parameter $\xi^{[\lambda\nu]}$. Inserting this gauge parameter, the TDiff invariance of the action thus implies
\begin{align}
    \delta_\xi S=&
    -\int\dd^4x\sqrt{g}\, \nabla^\mu(J_{\mu\nu})\partial_\lambda\xi^{[\lambda\nu]}=0
    ,
\end{align}
and integrating by parts, we find
\begin{align}
    \delta_\xi S=&
    \int\dd^4x \,\partial_\lambda \Big(\sqrt{g}\,\nabla^\mu J_{\mu\nu}\Big)\xi^{[\lambda\nu]}=0
    .
\end{align} 
Thus the TDiff Bianchi identity on the $J_{\mu\nu}$ tensor reads
\begin{align}
   \partial_{[\lambda} \Big(\sqrt{g}\,\nabla^\mu J_{\mu\nu]}\Big)=0
    .
\end{align}
In the particular case in which the action under consideration is the gravitational part of the action $S_G$ in \eqref{Tdiff_action}, we obtain
\begin{align}
 J_{\mu\nu} =\frac{1}{\kappa}\big(G_{\mu\nu}+a_5\mathcal{M}_{\mu\nu}\big) .
 \label{Jmn}
\end{align}
The Bianchi identity on the Einstein tensor $\nabla^\mu G_{\mu\nu}=0$ implies a TDiff Bianchi identity on the ${\mathcal M}_{\mu\nu}$ tensor which reads
\begin{align}
   \partial_{[\lambda} \Big(\sqrt{g}\,\nabla^\mu{\mathcal M}_{\mu\nu]}\big)=0
    .
\end{align}
The consequence of this identity is that the divergence of the term in brackets must be a gradient so we must have
\begin{equation}
\sqrt{g}\,\nabla^\mu{\mathcal M}_{\mu\nu}=\partial_\nu\mathcal{Q} ,
\label{eq:TDiffBianchi}
\end{equation}
for some $\mathcal{Q}$. This is precisely the relation \eqref{eq:divM} that we have obtained by direct computation. If we now consider on-shell configurations so that $\nabla^\mu{\mathcal M}_{\mu\nu}=0$, we finally obtain that $\mathcal{Q}$ is constant on-shell. 

Before proceeding, let us make a couple of relevant remarks. Firstly, notice that the sector that preserves full Diffs in \eqref{Jmn} corresponding to $G_{\mu\nu}$ does not contribute to the conserved quantity $\mathcal{Q}$ so that only the sector that breaks Diffs down to its TDiff subgroup contributes to this relation and therefore $\mathcal{Q}$ can be utilized to classify the novel TDiff solutions. 
The second relevant comment is that  \eqref{eq:TDiffBianchi} can be obtained without specifying any action so that the existence of the conserved quantity $\mathcal{Q}$ is guaranteed for a general TDiff theory. As commented above, this is in full agreement with the results of \cite{bello2024class}. The theory \eqref{Tdiff_action} is special among the class of TDiff theories because of the additional global GL(4,$\mathbb{R}$) symmetry that gives rise to the corresponding Noether currents. The GL(4,$\mathbb{R}$) symmetry can be factorised in terms of a dilation and an SL(4,$\mathbb{R}$). Since the latter is a subgroup of the TDiff gauge symmetry they do not give new on-shell conserved currents so we only expect to have the usual conserved current of dilations.

Notice that the Einstein equations \eqref{Einstein} can be rewritten in the standard form
\begin{equation}
    G_{\mu \nu} = \kappa (T_{\mu \nu}+T_{\mu \nu}^{g}) ,\label{Einstein2}
\end{equation}
with
\begin{align}
  T_{\mu \nu}^{g} = -\frac{a_5}{\kappa}  \mathcal{M}_{\mu \nu} .
\end{align}
As a matter of fact, $T_{\mu \nu}^{g}$ takes the form of a perfect fluid
\begin{align}
  T^{\mu \nu}_{g} = (\rho_g+p_g)u^\mu_g u^\nu_g -p_g g^{\mu\nu} ,
\end{align}
with
\begin{align}
    \rho_g&=\frac{a_5}{\kappa} \left(\frac{1}{8} (\partial_\mu \ln g)^2 + \frac{1}{2}\Box \ln g\right) \label{rho_g} ,\\
    p_g&= \frac{a_5}{\kappa} \left(\frac{1}{8} (\partial_\mu \ln g)^2 - \frac{1}{2}\Box \ln g\right) \label{p_g} ,
\end{align}
and where the fluid velocity is given by
\begin{align}
    u_\mu ^g=\frac{\partial_\mu \ln g}{\sqrt{(\partial_\mu \ln g)^2}} \; .
\end{align}
In order to identify the different degrees of freedom present in the theory, it is useful to rewrite \eqref{Tdiff_action} in a manifestly Diff invariant fashion by introducing additional Stueckelberg-like fields \cite{Henneaux:1989zc,bello2024class}. With that purpose, let us consider a 
vector field $A^\mu$ whose divergence can be written as
\begin{equation}
    \nabla_\mu A^\mu = \frac{1}{\sqrt{g}} \partial_\mu \left( \sqrt{g} A^\mu \right) .
\end{equation}
Thus, in the coordinate frame (TDiff frame) in which 
\begin{equation}
    \nabla_\mu A^\mu = \frac{1}{\sqrt{g}} ,\label{TDiff_frame}
\end{equation}
the gravitational action agrees with the Diff-invariant action given by 
\begin{align}
S_{G} =-\frac{1}{2\kappa}\int d^4x \sqrt{g}\Big[\,R-  a_5 (\partial \ln{ \nabla_\mu A^\mu})^2 \Big]. \label{Vector_action}
\end{align}
Notice that any TDiff transformation preserves the condition \eqref{TDiff_frame} as
$g$ is a TDiff scalar. 
Now, introducing a Lagrange multiplier $\lambda$, we can rewrite it in an equivalent form with an additional scalar field $\varphi$ as follows:
\begin{align}
    S_G &= -\frac{1}{2\kappa} \int\dd^4x \sqrt{g} R \nonumber \\ &+ \int\dd^4x \sqrt{g} \left[ \frac{1}{2}\partial_\mu \varphi \partial^\mu \varphi - \frac{\lambda}{2}\left( e^{\sqrt{\frac{\kappa}{a_5}}\varphi} -  \nabla_\mu A^\mu \right) \right] .
\end{align}
Varying with respect to $A^\lambda$ gives us $\partial_\mu \lambda = 0$, so that $\lambda \equiv \lambda_0$ is a constant and the vector field term is just a surface term. Thus, we end up with the following expression for the gravitational action\footnote[2]{Here $[\lambda_0] = [M]^4$, unlike \cite{bello2024class} where $[M_{\text{Pl}}^2\lambda_0] = [M]^4$}
\begin{equation}
    S_G= \int\dd^4x \sqrt{g} \left[ -\frac{R}{2\kappa}+\frac{1}{2}(\partial_\mu \varphi)^2 - \frac{\lambda_0}{2}e^{\sqrt{\frac{\kappa}{a_5}}\varphi} \right],
\end{equation}
where the relation between the metric determinant and the Diff scalar
in the TDiff frame reads
\begin{equation}
    \frac{1}{\sqrt{g}} = e^{\sqrt{\frac{\kappa}{a_5}}\varphi} \implies \varphi = -\frac{1}{2}\sqrt{\frac{a_5}{\kappa}}\ln{g} .\label{equiv}
\end{equation}
The field equation of motion gives us the relation
\begin{equation}
    \Box \varphi  = -\frac{\lambda_0}{2}\sqrt{\frac{\kappa}{a_5}}e^{\sqrt{\frac{\kappa}{a_5}}\varphi} ,
\end{equation}
so that we find an expression for $\lambda_0$
\begin{equation}
    \lambda_0 = -2 \sqrt{\frac{a_5}{\kappa}} e^{-\sqrt{\frac{\kappa}{a_5}}\varphi} \Box \varphi ,
    \label{lambda0}
\end{equation}
which can be expressed in terms of $g$ using (\ref{equiv}) so that we recover \eqref{constrain}. 

The presence of this constant of motion can also be understood from
the symmetries of the covariantized action \eqref{Vector_action}. As $A^\mu$ appears in the Lagrangian only through divergences $\nabla_\mu A^\mu$, the action presents a solenoidal shift symmetry, given by
\begin{align}
A^\mu \rightarrow A^\mu + K^\mu ,
\end{align}
with $\nabla_\mu K^\mu = 0$. The corresponding Noether current reads
\begin{align}
    j^\mu = &- \frac{a_5}{\kappa}\frac{\Box \ln{(\nabla_\lambda A^\lambda)}}{\nabla_\rho A^\rho} K^\mu ,
\end{align}
which can be rewritten in terms of $\lambda_0$ in \eqref{constrain} using \eqref{TDiff_frame} as
\begin{equation}
    j^\mu = \frac{1}{2} \lambda_0 K^\mu ,
\end{equation}
which is conserved over the equations of motion as expected
\begin{equation}
    \nabla_\mu j^\mu = \frac{1}{2}\left( K^\mu\partial_\mu \lambda_0 + \lambda_0 \nabla_\mu K^\mu \right) = 0 .
\end{equation}
This shows that $\lambda_0$ is not just a constant parameter in the action but a global 
degree of freedom related to the initial conditions imposed on the metric determinant  \cite{bello2024class}. Thus 
the original TDiff action \eqref{Tdiff_action} is equivalent to a family of Diff actions which contain an additional local scalar degree of freedom with an exponential potential. Interestingly, the scale of the potential is precisely set by the global degree of freedom $\lambda_0$.
\begin{align}
    S = &\int\dd^4x \sqrt{g}\left[ -\frac{R}{2\kappa} + \frac{1}{2}(\partial_\mu \varphi)^2 - \frac{\lambda_0}{2}e^{\sqrt{\frac{\kappa}{a_5}}\varphi} \right] \nonumber \\ &+ \int\dd^4x \sqrt{g} \mathcal{L}_m .
    \label{stuckelberg_action}
\end{align}
Given the presence of the global degree of freedom in \eqref{stuckelberg_action}, in the following, we will work with the explicit local action \eqref{Tdiff_action}. This approach will also allow us to understand the implications of the breaking of Diff symmetry in the description of cosmological perturbations. 

\section{FLRW background}
Before we start with the analysis of perturbations of the model in \eqref{Tdiff_action}, let us briefly review the evolution of the background metric \cite{Bello-Morales:2023btf} which, as expected, agrees with that corresponding to a cosmology with an additional scalar field with exponential potential \cite{copeland1998exponential}.

 We start with the spatially flat, homogeneous and isotropic Friedmann-Lemaître-Robertson-Walker background. Following \cite{Bello-Morales:2023btf} the corresponding line element is
\begin{align}
    \dd s^2 &= b^2(\tau)\dd\tau^2 - a^2(\tau) \delta_{ij} \dd x^i \dd x^j .
    \label{metricb}
\end{align}
Notice that since time reparametrizations are not TDiff transformations, in general we cannot fix the lapse function $b(\tau)$ that now becomes a physical degree of freedom. Since we will be working with the metric determinant as the new degree of freedom, it is interesting to rewrite the metric as
\begin{align}
    \dd s^2 &= \frac{g(\tau)}{a^6(\tau)}\dd \tau^2 - a^2(\tau) \delta_{ij} \dd x^i \dd x^j ,
    \label{metricg}
\end{align}
where $g(\tau) = b^2(\tau) a^6(\tau)$ is the absolute value of the  determinant of (\ref{metricb}). 

The energy-momentum tensor of the Diff matter in \eqref{Einstein}
takes the form of a perfect fluid
\begin{align}
T^{\mu\nu}=(\rho+p)u^\mu u^\nu -p g^{\mu\nu} ,   
\end{align}
where the 4-velocity reads
\begin{equation}
    u^\mu = \frac{a^3}{\sqrt{g}}\left( 1 , \vec{0}\right) ,
\end{equation}
and the corresponding energy conservation reads
\begin{align}
    \dot \rho +3\mathcal{H} (\rho +p)=0 , \label{cons}
\end{align}
with $\mathcal{H} = \frac{\dot{a}}{a} = \frac{1}{a}\frac{\dd a}{\dd\tau}$. On the other hand, Einstein equations read
\begin{align}
    \dot{\mathcal{H}} &= -\frac{a_5}{8}\mathcal{H}_g^2 + \frac{1}{2}\mathcal{H}_g \mathcal{H} - 3\mathcal{H}^2 - \frac{\kappa}{2}\frac{g}{a^6}(\rho + p) ,
    \label{backHcoord} \\ \nonumber \\ 
    \dot{\mathcal{H}}_g &= \frac{1}{4}\mathcal{H}_g(\mathcal{H}_g - 24\mathcal{H}) 
 + \frac{6}{a_5}\left( \mathcal{H}^2 - \frac{\kappa}{3}\frac{g}{a^6}\rho \right) ,
    \label{backHGcoord}
\end{align}
where, similarly, we have defined,  $\mathcal{H}_g = \frac{\dot{g}}{g} = \frac{1}{g}\frac{\dd g}{\dd\tau}$. 

Although the theory is not invariant under time reparametrizations, we can always make a change of variable in the  equations of motion in order to make simplifications. In cosmological perturbation theory, it is interesting to choose conformal time defined as $a^2 \dd\eta^2 = b^2 \dd\tau^2$, in which the background equations are 
\begin{align}
    \mathscr{H}' &=  -\frac{a_5}{8}\mathscr{H}_g^2 + \mathscr{H}^2 - \frac{\kappa }{2}a^2\left( \rho + p \right) \label{backHconf} , \\ \nonumber \\ 
    \mathscr{H}_g' &= - \frac{1}{4}\mathscr{H}_g \left( \mathscr{H}_g + 8 \mathscr{H} \right) + \frac{6}{a_5} \left( \mathscr{H}^2 - \frac{\kappa}{3}a^2\rho \right) ,\label{backHgconf}
\end{align}
where $\mathscr{H} = \frac{a'}{a} = \frac{1}{a}\frac{\dd a}{\dd\eta}$ and $\mathscr{H}_g = \frac{g'}{g} = \frac{1}{g}\frac{\dd g}{\dd\eta}$. 

In this specific background, the constant of motion in  Eq. (\ref{constrain}) takes the form, in conformal time
\begin{equation}
    \lambda_0 = \frac{a_5}{\kappa} \sqrt{g} a^{-2}\left( \mathscr{H}'_g + 2\mathscr{H}_g \mathscr{H} \right) .\label{eq:lambda0background}
\end{equation}
Note that in General Relativity, the two Einstein equations \eqref{backHconf} and \eqref{backHgconf} are not independent when using energy conservation \eqref{cons}. However, in the TDiff case, this 
is no longer the case, the three equations are independent, 
and this allows us to solve for the three independent functions 
$\mathscr{H}(a)$, $\mathscr{H}_g(a)$ and $\rho(a)$, once an equation of state $p=p(\rho)$ is given. Thus we find that the metric determinant $g(a)$ is a physical degree of freedom. 

The energy density and pressure associated to the 
metric determinant introduced in \eqref{rho_g} and \eqref{p_g} read
at the background level
\begin{align}
\rho_g&=\frac{a_5}{2\kappa a^2}\left[\mathscr{H}_g' + \frac{1}{4}\mathscr{H}_g \left( \mathscr{H}_g + 8 \mathscr{H} \right)\right] ,\\
p_g&=-\frac{a_5}{2\kappa a^2}\left[\mathscr{H}_g' - \frac{1}{4}\mathscr{H}_g \left( \mathscr{H}_g - 8 \mathscr{H} \right)\right] ,
\end{align}
so that
\begin{align}
    p_g=\omega_g \rho_g ,
\end{align}
with
\begin{equation}
    \omega_g = - 1 + \frac{a_5}{12} \frac{\mathscr{H}_g^2}{\mathscr{H}^2 - \frac{\kappa}{3}a^2 \rho} \; .
\end{equation}
Thus we find 
\begin{align}
    \mathscr{H}^2 &= \frac{\kappa}{3}a^2(\rho+\rho_g)\label{Fried_mod} ,\\
   \mathscr{H}_g^2 &= \frac{4\kappa}{a_5}a^2(\rho_g+p_g) ,
\end{align}
and also
\begin{align}
  \mathscr{H}'-\mathscr{H}^2 =  - \frac{\kappa }{2}a^2\big[(\rho + p)+(\rho_g + p_g) \big] . \label{Hp} 
\end{align}
From these equations it is possible to find explicit solutions and analyze  the dynamics of this system \cite{Bello-Morales:2023btf},\cite{copeland1998exponential}. For that purpose, let us assume that the ordinary matter component has a constant equation of state $p=\omega \rho$. In that case, there are different types of solutions which we will consider in this work:
\begin{itemize}
    \item {\bf GR solutions}: solutions with $\mathscr{H}_g = 0$  (alternatively, $\dot\varphi = \lambda_0 = 0$) are identical to those of General Relativity.
    In fact, in this case, \eqref{backHgconf} reduces to  the usual Friedmann equation, so we recover the Hamiltonian constraint.
    \item {\bf GR with stiff fluid solutions}: if $\mathscr{H}_g \neq  0$ but $\mathscr{H}_g' + 2 \mathscr{H}_g \mathscr{H} = 0$, which corresponds to $p_g=\rho_g$ (alternatively, $\dot \varphi \neq 0$, $\lambda_0 = 0$), the dynamic is equivalent to General Relativity plus a stiff matter fluid.
\item {\bf Tracker solutions}: solution with $\omega_g=\omega$ and
\begin{align}
    \mathscr{H}_g=6(\omega + 1) \mathscr{H} .\label{trackerhg}
\end{align}
In this case, $\rho_g$ tracks the dynamics of the matter component, i.e. 
\begin{align}
    \frac{\rho}{\rho_g}=-1 +\frac{1}{3a_5(\omega + 1)} .\label{trackerrho}
\end{align}

Imposing that both energies are positive, we find the condition that must be satisfied to get a tracking behaviour
\begin{align}
    a_5 < \frac{1}{3(\omega + 1)} .\label{a5tracklimits}
\end{align}
This can be summed in the following modified Friedmann equation
\begin{equation}
    \mathscr{H}^2 = \frac{\kappa}{3}\frac{a^2 \rho}{1-3a_5(\omega + 1)} = \frac{\kappa}{3} \frac{a^2\rho_g}{3a_5(\omega + 1)} ,\label{friedmanntrack}
\end{equation}
and in this case
\begin{equation}
    \mathscr{H}' = - \frac{\mathscr{H}^2}{2}(1 + 3\omega) .
\end{equation}

\item {\bf TDiff dominated solutions}: these are late-time attractors or early-time repulsors in which $\rho$ is subdominant and $\rho_g$ behaves as a fluid  with a constant equation of state
    \begin{align}
   \omega_g =\omega_g^\infty=-1+\frac{1}{3a_5}  .\label{vacuum_back}
\end{align}

In this case
\begin{align}
    \mathscr{H}^2 =&\, \frac{\kappa}{3}a^2\rho_g ,\\
    \mathscr{H}_g=&\,\frac{2}{a_5} \mathscr{H} .\label{eq:HsTDiffattractor}
\end{align}
This solution can also be obtained as the particular limit of the tracker solution that saturates the inequality  (\ref{a5tracklimits}) and therefore $\rho/\rho_g = 0$.

\end{itemize}
Apart from these particular solutions, the general behaviour of the system can be summarized as follows

\begin{itemize}
    \item In the dominant regime $\rho_g \gg \rho$, $\rho_g$ asymptotically behaves as a $\omega_g^\infty$ fluid or tracks the most dominant component.
    \item In the subdominant regime $\rho_g \ll \rho$, $\rho_g$ interpolates between a stiff matter fluid at early times and a cosmological constant at late times.
    \item If $\mathscr{H}'_g + 2\mathscr{H}_g \mathscr{H} < 0$, or $\lambda_0 < 0$ (which corresponds to negative potential energy) there are recolapsing solutions with negative values for $\rho_g$.
\end{itemize}

In the following, we will mainly focus on the perturbations around two of the previous solutions. 
The first solution $\mathscr{H}_g = 0$, in which the new scalar degree of freedom does not contribute at the background level so that one recovers the Hamiltonian constraint and standard General Relativity dynamics. On the other hand, we will consider perturbations around the tracker solution in which the new scalar degree of freedom tracks the material sector. 

\section{Minisuperspace analysis}

The cosmological evolution described in the precedent Section admits an interesting interpretation as geodesic motion. This view is derived from the formulation of the background system in the minisuperspace. In the standard case of theories with full Diffs, the lapse is non-dynamical and acts as a Lagrange multiplier so the minisuperspace action describes a constrained system. In the TDiff case that we are treating here, the lapse is fully dynamical and the minisuperspace formulation will describe an unconstrained system with two degrees of freedom. For the sake of generality and to illustrate the special character of the theory \eqref{Tdiff_action} among a more general class of TDiff theories, we will momentarily promote the parameter $a_5$ to be an arbitrary function of the determinant so that $a_5=a_5(g)$.  This will allow us to show how the theory \eqref{Tdiff_action} with constant $a_5$ is singled out from an enhanced symmetry in the minisuperspace. Let us then consider the minisuperspace action without a matter sector that, in the variables $a(\tau)$ and $g(\tau)$ and after integration by parts, can be written in coordinate time $\tau$ as
\begin{equation}
    \mS= \frac1{2\kappa}\int\dd \tau\frac{a^6}{\sqrt{g}}\left[-6\frac{\dot{a}^2}{a^2}+\frac{a_5(g)}{4g^2}\dot{g}^2\right].
\end{equation}
This minisuperspace action can be expressed in the following suggestive form
\begin{equation}
    \mS=-\frac1{2\kappa}\int\dd \tau \,G_{ab}(X) \dot{X}^a\dot{X}^b ,
\end{equation}
where we have defined $X^a=(T,X)$ with $T=\log a$ and $X=\log g$ and we have introduced the metric
\[
G_{ab}=
6e^{6T-X/2}\begin{pmatrix}
1 & 0 \\[6pt]
0 & -\dfrac{a_5(X)}{24}
\end{pmatrix}.
\]
Thus, the solution of the system corresponds to the geodesic motion in a 2-dimensional meta universe with metric $G_{ab}$. The line element in the meta universe is given by
\begin{equation}
    \dd s^2=6e^{6T-X/2}\left(\dd T^2-\frac{a_5(X)}{24}\dd X^2\right),
\end{equation}
so the scale factor can be associated to a temporal coordinate and the metric determinant $g$ to a spatial coordinate. The above line element already shows that the theory with constant $a_5$ is special because the meta metric $G_{ab}$ becomes flat, i.e., the motion corresponds to geodesics in Minkowski. This can be seen by going to null coordinates or, more directly, by computing the Ricci scalar, that is given by \
\begin{equation}
  R(G)= e^{\frac{X}{2}-6T}\frac{a_5'}{a_5^2} \; .
\end{equation}
This shows explicitly that only for $a_5'(X)=0$, the Ricci vanishes and, since it is a 2-dimensional metric, the full Riemann tensor vanishes, i.e., the meta metric $G_{ab}$ reduces to Minkowski. This property makes it manifest that a constant $a_5$ leads to a maximally symmetric meta universe with symmetry group ISO(1,1). This symmetry corresponds to translations and one-dimensional boosts in the meta universe. 

The enhanced symmetry found in the minisuperspace for $a_5'=0$ simply reflects that the full theory for that case has an additional dilation symmetry (see e.g. \cite{bello2024class}). It is interesting to note that having a constant $a_5$ is also the reason why the potential in the equivalent scalar representation turns out to be an exponential potential and this is precisely the type of potential identified in \cite{Chiba:2024iia} as having an additional conformal Killing vector. Thus, we have recovered an analogous result for our class of TDiff invariant theories. From now on, we will focus again on this maximally symmetric case with $a_5'(g)=0$.

The 2-dimensional Poincaré invariance of the minisuperspace action gives rise to the existence of the corresponding three conserved charges. Another conserved quantity can be derived from the invariance under time shifts $\tau\to\tau+\tau_0$ that is proportional to the Lagrangian of the particle moving in the metaspace i.e. $L=-\frac1{2\kappa}G_{ab}\dot{X}^a\dot{X}^b$. This conserved quantity simply reflects the usual result that the norm of the momentum of the particle is constant. In our system, we can then use this constant of motion to delimitate the evolutions associated to the disconnected regions that correspond to time-like, space-like and null geodesics in the metauniverse.

In order to solve the system, we can exploit the fact that the motion occurs in a flat meta universe so we can choose coordinates where $G_{ab}=\eta_{ab}$ and the solutions reduce to straight lines. Alternatively, we can introduce null coordinates $U_\pm=T\pm\sqrt{\tfrac{a_5}{24}}X$ so the metric becomes
\begin{equation}
    \dd s^2= 6e^{\lambda_+U_+} e^{\lambda_-U_-}\dd U_+\dd U_- ,
\end{equation}
with
\begin{equation}
    \lambda_\pm=3\mp\sqrt{\frac{3}{2a_5}} .
\end{equation}
If, restricting ourselves to $a_5 \neq \frac{1}{6}$ so that $\lambda_+\neq 0$,  we further change to $y_{\pm}=\lambda_\pm^{-1}e^{\lambda_{\pm}U_\pm}$ we finally obtain the familiar Minkowski metric in null coordinates
\begin{equation}
    \dd s^2= 6\dd y_+\dd y_- .
\end{equation}
The symmetries are now apparent. We have $y_\pm$-translations invariance that leads to momentum conservation
\begin{equation}
    P_{\pm}=\dot{y}_{\pm} , \label{momc}
\end{equation}
as well as boosts realised as the combined dilation transformation $y_{\pm}\to \alpha^{\pm1}y_{\pm}$ for a constant $\alpha$, as usual in null coordinates, with the associated charge
\begin{equation}
K=P_+y_--P_-y_+ .    
\end{equation}
In terms of the original variables $a$ and $g$, these conserved charges translate to
\begin{eqnarray}
P_{\pm}&=&\frac{1}{\lambda_\pm}\frac{\dd}{\dd \tau}\left[a^{\lambda_{\pm}}g^{\pm\sqrt{\tfrac{a_5}{24}}\lambda_{\pm}}\right]\nonumber\\
&=&a^{\lambda_{\pm}}g^{\pm\lambda_{\pm}\sqrt{\tfrac{a_5}{24}}}\Big( \mathcal{H}\pm\sqrt{\tfrac{a_5}{24}}\mathcal{H}_g\Big) ,\\
K&=&-\frac{1}{\lambda_+ \lambda_-}\sqrt{\frac{6}{a_5}}\frac{a^6}{\sqrt{g}}\Big(\mathcal{H}-\frac{a_5}{2}\mathcal{H}_g\Big) ,
\end{eqnarray}
where $P_+P_- = 0$, $P_+ + P_- \neq 0$ corresponds to the stiff matter solution commented in the previous section, and $K = 0$ corresponds to the TDiff-dominated solution. As seen in \cite{Bello-Morales:2023btf}, in vacuum, expanding stiff matter solutions have two branches: one with $P_+ = 0$ which implies $\mathcal{H}_g < 0$ that we will denote $H_g^-$ solution,  and one with $P_- = 0$ which implies $\mathcal{H}_g > 0$ and that we will
denote $H_g^+$ solution. 

The constant $K$ can be easily deduced in the coordinates $(T,X)$ as the charge associated with the symmetry $T\to T+c$, $X\to X+12c$ for a constant $c$. This is how boosts look in these coordinates. The invariance under time translations mentioned above allows us to construct the following conserved charge 
\begin{equation}
    P_+P_- =\frac{a^6}{\sqrt{g}}\Big(\mathcal{H}^2 - \frac{a_5}{24}\mathcal{H}_g^2\Big) = \frac{1}{6}\kappa\lambda_0 ,
\end{equation}
which is also the constant of motion associated to the TDiff invariance given in \eqref{eq:lambda0background}. 

The momentum conservation \eqref{momc} allows us to obtain the geodesics that describe the cosmological evolution in the $y_\pm$ coordinates as
\begin{equation}
    y_\pm=P_\pm \tau +y^0_{\pm} ,\label{geodesic_integrated}
\end{equation}
with $y_\pm^0$ some integration constants related to $K$. Defining $\tau_\pm^0$ as $y_\pm(\tau^0_\pm)=0$, we find the following ordering between zeros of $y_\pm$
\begin{equation}
    \tau_{+}^0 - \tau_-^0 = \frac{K}{\lambda_0} .
\end{equation} 
We have thus fully integrated the cosmological evolution of the TDiff theory without matter. The solutions can be classified according to the character of the geodesics in the auxiliary meta space, which is characterized by the 
Lagrangian itself that remains constant over the geodesics
\begin{equation}
L= -\frac{3}{\kappa}P_+P_-\equiv - \frac{\lambda_0}{2} .
\end{equation}
Indeed, using $\lambda_0$ and the geodesic equation \eqref{geodesic_integrated}, we can classify the character of geodesics since
\begin{equation}
    \dd s^2 = 6P_+P_-\dd\tau^2 = \kappa \lambda_0 \dd\tau^2 .
\end{equation}
We find the following causal structure
\begin{equation}
     \begin{cases}
    \lambda_0 < 0 \implies \text{Spacelike}, \\ \lambda_0 = 0 \implies \text{Null}, \\
     \lambda_0 > 0 \implies \text{Timelike}.
\end{cases}
    \end{equation}
Null geodesics that correspond to either $y_{+}=y^0_{+}$ or $y_{-}=y^0_{-}$, i.e., vanishing momentum component, are associated to a vanishing $\lambda_0$. On the other hand, the solutions associated to time-like or space-like geodesics have $\lambda_0\neq0$ and non-vanishing momentum. Furthermore, the three types of solutions belong to disconnected regions in phase space separated by the light cone so the phase space inherits the causal structure of Minkowski spacetime.

\begin{figure}
\centering
    \includegraphics[width=\linewidth]{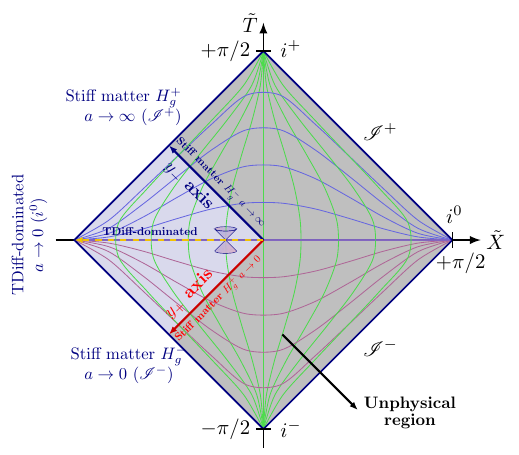}
    \caption{Penrose-Carter diagram of Minokwski minisuperspace $\left(a_5 < \frac{1}{6}\right)$ where the unphysical region $\lambda_\pm y_\pm < 0$ is shaded. Negative spacelike infinity $i^0$ corresponds to TDiff-dominated solution with vanishing scale factor (either Big Bang or Big Crunch). Lightlike infinities $\mathscr{I}^\pm$ as well as $y_\pm = 0$ correspond to stiff matter solutions. Timelike geodesics (green curves) evolves from stiff matter Big Bang to asymptotic expansion. Spacelike geodesics, going from stiff matter to TDiff-dominated solutions, are plotted in blue and red according to their different asymptotic behaviour. Figure adapted from  \cite{Neutelings2021Penrose}.}
    \label{fig:penrosecartera5small}
\end{figure}

\begin{figure}
\centering
    \includegraphics[width=\linewidth]{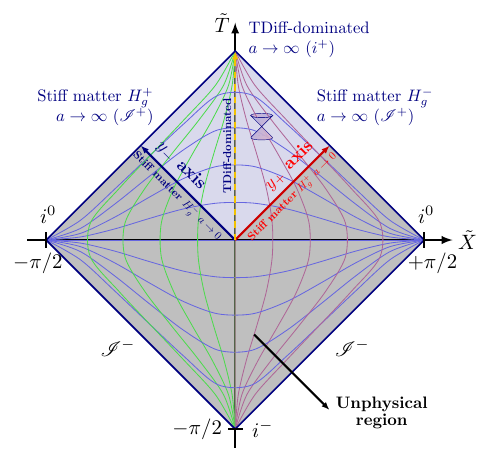}
    \caption{Penrose-Carter diagram of Minokwski minisuperspace $\left(a_5 > \frac{1}{6}\right)$ where the unphysical region $\lambda_\pm y_\pm < 0$ is shaded. Lightlike infinities $\mathscr{I}^\pm$ and $y_\pm = 0$ limits correspond to stiff matter solutions, and the positive timelike infinity $i^+$ corresponds to the TDiff-dominated solution. Spacelike geodesics travel between stiff matter solutions.  Timelike geodesics, going from stiff matter to TDiff-dominated solutions, are plotted in green and red according to their different asymptotic behaviour. Different expanding or recollapsing Universes are possible. Figure adapted from \cite{Neutelings2021Penrose}.}
    \label{fig:penrosecartera5big}
\end{figure}

The scale factor $a(\tau)$ and the determinant $g(\tau)$ can be found from the geodesic solution 
\begin{equation}
    a(\tau) = \left( \lambda_+ y_+ \right)^{\frac{1}{2\lambda_+}} \left( \lambda_- y_- \right)^{\frac{1}{2\lambda_-}} ,
\end{equation}
\begin{equation}
    g(\tau) = \left( \lambda_+ y_+ \right)^{\frac{1}{\lambda_+}\sqrt{\frac{6}{a_5}}} \left( \lambda_- y_- \right)^{-\frac{1}{\lambda_-}\sqrt{\frac{6}{a_5}}} .
\end{equation}
Given $\lambda_\pm y_\pm = e^{\lambda_\pm U_\pm}$, the physical regions correspond to $\lambda_\pm y_\pm > 0$. As these solutions corresponds to straight lines in Minkowski, we can draw their Penrose-Carter diagram for the $\lambda_\pm y_\pm > 0$ quarter. Physical attractors and repulsors correspond to TDiff-dominated solutions \eqref{vacuum_back} with $K = 0$, and $H_g^+$,$H_g^-$ stiff matter solutions with $\omega = 1$. Different signs of $P_\pm$, $K$ correspond to the different families of geodesics described in Figs. \ref{fig:penrosecartera5small}, \ref{fig:penrosecartera5big}.

\begin{figure}
\centering
    \includegraphics[width=\linewidth]{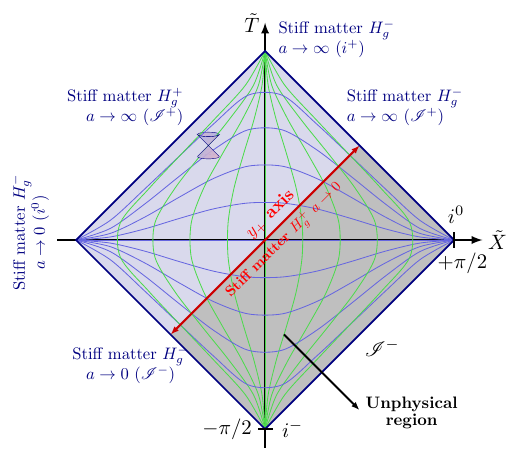}
    \caption{Penrose-Carter diagram of Minokwski minisuperspace $\left(a_5 = \frac{1}{6}\right)$ where the unphysical region $\lambda_- y_- < 0$ is shaded. Null, timelike and spacelike geodesics travel between stiff matter attractors and repulsors corresponding to lightlike infinities $\mathscr{I}^\pm$, positive timelike infinity $i^+$ and negative spacelike infinity $i^0$ respectively, where cosmic expansion or recollapses are possible. Figure adapted from \cite{Neutelings2021Penrose}.}
    \label{fig:penrosecartera516}
\end{figure}

For the particular case $a_5 = \frac{1}{6}$, $\lambda_+ = 0$ and $y_+ = U_+$, the line element reads
\begin{equation}
    \dd s^2 = 6e^{6U_-}\dd U_+ \dd U_- \; ,
\end{equation}
and $K$ now takes the form
\begin{align}
    K = \frac{1}{6}&\frac{a^6}{\sqrt{g}}\left( \mathcal{H} + \frac{1}{12}\mathcal{H}_g \right) \nonumber \\ - &\frac{a^6}{\sqrt{g}}\left( \mathcal{H} - \frac{1}{12}\mathcal{H}_g \right) \left( \ln{a} + \frac{1}{12}\ln{g} \right) .
\end{align}
Expressions for $a(\tau)$, $g(\tau)$ now read
\begin{equation}
    a(\tau) = e^{\frac{1}{2}\left( P_+ \tau + y_+^0 \right)} \sqrt[12]{ 6P_- \tau + 6y_-^0 } \; ,
\end{equation}
\begin{equation}
    g(\tau) = \frac{e^{6\left( P_+ \tau + y_+^0 \right)}}{6P_- \tau + 6y_-^0} \; .
\end{equation}
In this case, negative values of $y_+$ are physical and the diagram corresponds to the $y_- > 0$ half of the square, see Fig. \ref{fig:penrosecartera516}.

Solutions shown in Figs.\ref{fig:penrosecartera5small}-\ref{fig:penrosecartera516} agree with the different regions found in \cite{Bello-Morales:2023btf}.

\subsection{Non-zero matter sector}

We can now consider what happens when a matter sector is included. We will particularize to a perfect fluid and employ the EFT description based on three scalar fields $\phi^a$ in the configuration $\phi^a=x^a$ \cite{Ballesteros:2012kv}. The Lagrangian of a perfect fluid is given by $\mathcal{L}=F(b)$ where $b=\det\partial_\mu\phi^a\partial^\mu\phi^b$. The mini-superspace action of the matter sector can be written as
\begin{equation}
\mS_{\text{matter}}=-\int\dd \tau\sqrt{g} F(a^{-6}) .
\end{equation}
The equation of state of the fluid is given by $\omega=-1+2\tfrac{\dd \log F}{\dd \log b}$ so a fluid with constant equation of state is described by $F\propto b^{(1+\omega)/2}$. In the presence of this matter sector, the ISO(1,1) symmetry is broken in general and only the symmetry under time shifts remains so we only retain the conserved quantity 
\begin{equation}
 \lambda_0 = \frac12 G_{ab}\dot{X}^a\dot{X}^b+V(X^a) , \label{minisuperspacematter}
\end{equation} 
with $V(X^a)=V_0e^{X/2-3(1+\omega)T}$. A special case arises for $\omega=1$ for which the homogeneous component of ISO(1,1) is preserved, which means that a stiff fluid emerges as a case with an enhanced symmetry. This may explain why null geodesics with $\lambda_0=0$ in the presence of a stiff fluid are special. We can elaborate a bit more on this. The minisuperspace Lagrangian in the presence of a stiff fluid and in the coordinates $y_{\pm}$ can be expressed as
\begin{equation}
    L_{\text{stiff}}=-3\dot{y}_+\dot{y}_--\frac{\tilde{V}_0}{y_+y_-} ,
\end{equation}
where we have defined $\tilde{V}_0$ to absorb all the constants. From this expression, the scale invariance $y_{\pm}\to \alpha^{\pm1}y_{\pm}$ is manifest and we can identify the following two conserved quantities:
\begin{align}
    \lambda_0=&-3\dot{y}_+\dot{y}_-+\frac{\tilde{V}_0}{y_+y_-} ,\\
    K=&\dot{y}_+y_--\dot{y}_-y_+ .
\end{align}
It is useful to exploit the invariance under boosts and work with coordinates $y_{\pm}=e^{\pm\chi}y$ so the minisuperspace Lagrangian reads
\begin{equation}
L_{\text{stiff}}=-3\dot{y}^2+3y^2\dot{\chi}^2-\frac{\tilde{V}_0}{y^2} \; .
\end{equation}
The conserved charge of boosts translates into $y^2\dot{\chi}=k$ so we have
\begin{align}
    \lambda_0=&-3\dot{y}^2-\frac{\tilde{V}_0-3k^2}{y^2} \; .
\end{align}
Thus, we see that we obtain a shift of $\tilde{V}_0$ and, hence, we have that a solution with a stiff fluid is equivalent to a solution in a TDiff dominated regime. This was to be expected because the stiff fluid solution of the pure TDiff sector is not modified (at the background level at least) by adding another comoving stiff fluid. In this sense the boost symmetry of the stiff fluid could have been deduced from the symmetry of the pure TDiff system. 

Another interesting case is the tracker solution described in \eqref{trackerhg} and \eqref{trackerrho}. In the minisuperspace, this translates into
\begin{equation}
    \dot{X} = 6(\omega + 1)\dot{T} , \label{trackmnss}
\end{equation}
which implies $V = V_0e^C$ with $C = X-6(\omega + 1)T$ an integration constant. This means that tracker solutions correspond to trajectories on equipotential surfaces. Therefore, the effective potential is constant on tracker solutions so that the trajectories are the same as in vacuum but with a redefined value of $\lambda_0\to\lambda_0-V_0e^{C}$. Plugging \eqref{trackmnss} into \eqref{minisuperspacematter} gives us
\begin{equation}
    e^{-C}\lambda_0 = -3e^{3\left( 1 - \omega \right)T} \left(1 - \frac{3}{2a_5}(\omega + 1)^2 \right)\dot{T}^2 + V_0 ,
\end{equation}
which implies that $\dot{T} \propto e^{-\frac{3}{2}(1-\omega)T}$. In coordinate time, this implies $\dot{a} \propto a^{-\frac{1}{2}(1-3\omega)}$ and translating this  result into cosmological time, we obtain $a(t) \propto t^{\frac{2}{3(\omega + 1)}}$. Thus we recover the expected evolution of the scale factor from the minisuperspace point of view in the EFT description of the perfect fluids.

\section{TDiff perturbation theory}
Let us now explore the cosmological perturbations when we only have a TDiff symmetry. We will consider scalar perturbations of the FLRW metric in coordinate time \cite{Maroto:2023toq}
\begin{align}
    \dd s^2 &= \frac{g(\tau)}{a^6(\tau)}(1 + 2\Phi)\dd\tau^2 - 2a^2(\tau)B_{,i}\dd x^i \dd\tau \nonumber \\ &- a^2(\tau)\big[(1-2\Psi)\delta_{ij} + 2E_{,ij}\big]\dd x^i \dd x^j .\label{pertmetric}
\end{align}

Let us first consider the gauge transformations of the metric potentials \footnote{Note that our $B$ metric potential is related to the $\hat B$ metric potential used in \cite{Mukhanov:1990me} through \begin{equation}
    B = \frac{d\eta}{d\tau}\hat{B} = \frac{\sqrt{g}}{a^4}\hat{B}
\end{equation}}. Because of the transversality condition, the gauge transformation
\begin{align}
    x^\mu \rightarrow x^\mu + \xi^\mu ,
\end{align}   
is restricted as
\begin{align}
 \partial_\mu \xi^\mu = \dot{\xi}^{0} + \nabla^2 \xi = 0 ,
    \label{tdiff_condition}
\end{align}
where $\xi^i = \partial_i \xi$. The metric potentials transform as in GR
\begin{equation}
    \Phi \rightarrow \Phi - \frac{1}{2}\left(\mathcal{H}_g - 6\mathcal{H}\right)\xi^0 - \dot{\xi}^{0} ,
\end{equation}
\begin{equation}
    \Psi \rightarrow \Psi + \mathcal{H}\xi^0 ,
\end{equation}
\begin{equation}
    B \rightarrow B + \frac{g}{a^8}\xi^0 - \dot{\xi} ,
\end{equation}
\begin{equation}
    E \rightarrow E - \xi .
\end{equation}
It will be also useful below to consider perturbations 
of a scalar field around a homogeneous background
\begin{align}
 \phi=\phi_0(\tau)+\delta \phi ,
\end{align}
so that the perturbation transforms as
\begin{equation}
    \delta \phi \rightarrow \delta \phi - \xi^0 \dot{\phi}_0 .
\end{equation}
We introduce the determinant perturbation, $\delta g$
\begin{equation}
    g = g_0 + \delta g ,
\end{equation}
and the determinant contrast perturbation
\begin{equation}
    \delta_g = \frac{\delta g}{g_0} = 2\Phi - 6\Psi + 2\nabla^2 E ,
    \label{deltag}
\end{equation}
which transforms as
\begin{equation}
    \delta_g \rightarrow \delta_g - 2\left( \dot{\xi}^{0} + \nabla^2 \xi \right) - \mathcal{H}_g \xi^0 = \delta_g - \mathcal{H}_g \xi^0 ,
\end{equation} 
that corresponds to the trace of the metric perturbation and
where in the last step we have used the transverse condition
in \eqref{tdiff_condition}. This could be derived from the fact that $g$ is a TDiff scalar, so it transforms as $\delta g \rightarrow \delta g - \xi^0 \partial_0 g$. Notice that for GR background solutions  ($\mathcal{H}_g = 0$), $\delta_g$ is gauge invariant, which is a consequence of a trivial TDiff extension of the Stewart-Walker lemma \cite{Stewart:1974uz}.

It will be particularly useful to have an expression for the perturbation of the constant of motion $\lambda_0$ in \eqref{constrain}. In conformal time, it reads
\begin{align}
    \frac{\kappa}{a_5}\delta \lambda_0 &= \sqrt{g_0} \Box_0 \delta_g + \sqrt{g_0} a^{-2} \mathscr{H}_g \left( \frac{\delta_g'}{2} - 2\Phi' \right)  \nonumber \\ 
    &+ \sqrt{g_0}a^{-2}(\mathscr{H}_g' + 2\mathscr{H}_g \mathscr{H})\left( \frac{\delta_g}{2} - 2\Phi \right) \nonumber \\ &- a^2 \mathscr{H}_g \nabla^2 B .\label{deltaLambda0}
\end{align}
Notice that since $\delta \lambda_0$ is constant, the left hand side vanishes for non-zero modes of perturbations. 
In particular, evaluated on the GR background solutions with $\mathscr{H}_g = 0$, the result is simplified as
\begin{align}
   \delta \lambda_0 = \frac{a_5}{\kappa} \sqrt{g_0} \Box_0 \delta_g ,\label{deltaLambda0Hg0}
\end{align}
where $\Box_0$ denotes the D'Alembertian operator for the background metric. Since $\delta \lambda_0$ is just a constant and $\mathscr{H}_g = 0$ implies $g_0$ is also constant, this implies $\Box_0 \delta_g$ is conserved in this case, which is clear from \eqref{consM_0} and \eqref{consM_i}.

On the other hand, evaluated over the tracker solution, we find
\begin{align}
    \frac{\kappa}{a_5}\delta \lambda_0 &= \sqrt{g_0} \Box \delta_g + 6\sqrt{g_0} a^{-2} (\omega + 1)\mathscr{H} \left( \frac{\delta_g'}{2} - 2\Phi' \right) \nonumber \\ &- 9\sqrt{g_0}a^{-2}(\omega + 1)(\omega - 1)\mathscr{H}^2\left( \frac{\delta_g}{2} - 2\Phi \right) \nonumber \\ &-  6 a^2 (\omega + 1)\mathscr{H} \nabla^2 B .\label{deltaLambda0tracker}
\end{align}

\subsection{Gauge-invariant metric potentials}

We can also build gauge invariant metric potentials as in General Relativity. As we have one less gauge freedom, we have three different gauge invariant potentials
\begin{align}
    \Phi_{\text{gi}} = \Phi &+ \frac{a^8}{2g_0}\left( \mathcal{H}_g - 6\mathcal{H} \right)(\dot{E} - B) \nonumber \\ &- \frac{a^6}{g_0}\frac{d}{d\tau}(a^2(\dot{E}-B)) ,
\end{align}
\begin{align}
    \Psi_{\text{gi}} = \Psi + \frac{a^8}{g_0}\mathcal{H}(\dot E-B) ,
\end{align}
\begin{align}
    \varpi = \frac{\dot\Psi}{\mathcal{H}} - \frac{\dot{\mathcal{H}}}{\mathcal{H}^2}\Psi - \nabla^2 E .
    \label{sigmavar}
\end{align}
The first two, $\Phi_{\text{gi}}$ and $\Psi_{\text{gi}}$, are the usual Bardeen potentials and are invariant under general coordinate transformations. The third one $\varpi$ is a TDiff invariant Bardeen potential
\begin{equation}
    \varpi \rightarrow \varpi + \dot{\xi}^{0} + \nabla^2 \xi = \varpi ,
\end{equation}
where in the last step we have used the transversality condition. 

Notice that in the $\dot{E}-B = 0$ gauge, we have $\Phi_{\text{gi}} = \Phi$, $\Psi_{\text{gi}} = \Psi$. In fact, the usual Newtonian gauge $E = B = 0$ is a particular case of this gauge choice. Notice also that since in TDiff we only have one gauge freedom,  we cannot fix the entire $E=B=0$ gauge.

The curvature perturbation $\zeta$ has the same expression as in GR in term of the Bardeen potentials. In conformal time

\begin{equation}
    \zeta = \Phi_{\text{gi}} + \frac{\mathscr{H}\left(\mathscr{H}\Phi_{\text{gi}} + \Psi_{\text{gi}}' \right)}{\mathscr{H}^2 - \mathscr{H}'} \; .\label{zetadef}
\end{equation}

\subsection{Mukhanov-Sasaki variables}
Combining the metric and scalar field perturbations, it is possible to construct the so-called Mukhanov-Sasaki gauge invariant variable as
\begin{align}
    \pi = \delta \phi + \frac{\dot\phi_0}{\mathcal{H}}\Psi ,
    \label{pivar}
\end{align}
which is invariant under full diffeomorphisms. However, now it is possible to construct a second Mukhanov-Sasaki variable which is
invariant under TDiff restricted gauge transformations. Such a variable can be built as a linear combination of the first one and the TDiff Bardeen potential
\begin{align}
    \sigma = \varpi - \frac{\kappa \dot\phi_0}{2\mathcal{H}} \pi .
    \label{sigmavar}
\end{align}
More explicitly, it can be written as 
\begin{align}
    \sigma = \frac{\dot\Psi}{\mathcal{H}} - \left( \frac{\dot{\mathcal{H}}}{\mathcal{H}^2} + \frac{\kappa \dot\phi_0^2}{2\mathcal{H}^2} \right)\Psi - \frac{\kappa \dot\phi_0}{2\mathcal{H}} \delta \phi - \nabla^2 E .\label{defsigma}
\end{align}
This variable will be crucial in later sections.

\section{Perturbed Einstein equations}

Let us now perturb the Einstein equations in (\ref{Einstein2}). To first order in scalar perturbations, we get 
\begin{equation}
    \delta G^\mu_{\; \; \nu} = \kappa\left( \delta T^\mu_{\; \; \nu} + \delta T^\mu_{g \; \nu} \right) .
\end{equation}
The explicit expressions for the perturbed Einstein and energy-momentum tensors can be found in Appendix \ref{AppendixA}. Also in the same Appendix it is possible to find the expressions for the perturbed conservation equations
\begin{align}
    \delta(\nabla_\mu T^\mu_{\; \; \nu}) = \delta(\nabla_\mu T^\mu_{g \;\nu}) = 0 .\label{Mcons}
\end{align}

The full expression for the matter-fields 4-velocity looks as follows\footnote{Coordinate 3-velocity $v^i$ is related with the usual conformal 3-velocity $\hat{v}^i=dx^i/d\eta$ through
\begin{equation}
    v^i = \frac{dx^i}{d\tau} = \frac{d\eta}{d\tau} \frac{dx^i}{d\eta} = \frac{\sqrt{g}}{a^4} \hat{v}^i
\end{equation}
} 
\begin{equation}
    u^\mu = \frac{a^3}{\sqrt{g}}\left( 1 - \Phi, v^i \right) .
\end{equation}

From \eqref{rho_g} and \eqref{p_g}, we can define the perturbed energy density and pressure of the scalar graviton as
\begin{align}
    \delta \rho_g &= \delta T^0_{g \; 0} = - \frac{a_5}{\kappa}\delta \mathcal{M}^0_{\; 0} ,\label{deltarhog} \\ \delta p_g &= - \frac{1}{3}\delta T^i_{g \; i} = \frac{a_5}{3\kappa}\delta \mathcal{M}^i_{\; i} .\label{deltapg}
\end{align}
Notice that
\begin{equation}
    \delta T^i_{g \; j} = - \delta p_g \delta^i_{\; j}  .\label{dTij}
\end{equation}

\subsection{$\delta_g = 0$ gauge and speed of sound}

This is the comoving gauge for the TDiff perturbation $\delta T^\mu_{g\;\nu}$. Indeed, we can see  from (\ref{deltaM0i}) that $\delta T^0_{g \; i} = 0$ in this gauge. Using (\ref{deltaLambda0}), we also obtain in this case
\begin{align}
    \delta \rho_g &= - \frac{a_5}{4\kappa}\frac{a^6}{g}\mathcal{H}_g^2 \Phi ,\\ \delta p_g &= - \frac{a_5}{4\kappa}\frac{a^6}{g}\mathcal{H}_g^2 \Phi .
\end{align}
Thus we can just compute the speed of sound of the scalar graviton perturbations from the ratio of the pressure and energy density perturbations in the comoving gauge 
\begin{equation}
   c_{sg}^2= \frac{\delta p_g}{\delta \rho_g} = 1 .
\end{equation}
As expected for a scalar field perturbation. On the other hand, the adiabatic sound speed is given by
\begin{equation}
    c_{ag}^2 = \frac{\dot p_g}{\dot \rho_g} = -1 + (\omega_g + 1)\frac{2\partial_\tau \ln{\mathcal{H}_g} - \mathcal{H}_g + 6 \mathcal{H}}{\partial_\tau \ln{\rho_g}} .\label{adiabatic_speed_tdiff}
\end{equation}
Notice that in the tracker regime when $\omega_g = \omega$, using \eqref{trackerhg} and \eqref{trackerrho}, we find $c_{ag}^2 = \omega$. In the TDiff dominated attractor we similarly obtain $c_{ag}^2=\omega_g^\infty$ with $\omega_g^\infty$ given in \eqref{vacuum_back}.

\subsection{$\dot{E} - B = 0$ gauge}

It is particularly useful to work in the $\dot{E} - B = 0$ gauge\footnote{This gauge corresponds to $\hat E'- \hat{B} = 0$ in conformal time, using \cite{Mukhanov:1990me} metric potentials}, in which Einstein equations take a similar form to those of GR in the longitudinal gauge. Thus for the spatial components of Einstein equations 
\begin{align}
\delta G^i_{\; j} =\kappa \left(\delta T^i_{\; j} + \delta T^i_{g \; j} \right) ,
\end{align}
and taking into account that for perfect fluids $\delta T^{i}_{\; j} \propto \delta^i_{\; j}$, and $\delta{T}^{i}_{g \; j} \propto \delta^{i}_{\phantom{a}j}$  we can write for $i\neq j$
\begin{equation}
    \partial_i \partial_j \left( \delta_g + 4\Psi - 2\nabla^2 E \right) = 0 ,
\end{equation}
where we have used \eqref{deltaGij} and \eqref{deltaMij}. This is equivalent,  using \eqref{deltag}, to
\begin{equation}
    \partial_i \partial_j ( \Phi - \Psi ) = 0 .\label{EBgaugecondition}
\end{equation}
Thus we obtain
\begin{align}
\Phi = \Psi .
\end{align}
Notice also that in this gauge $\Psi$ and $\Phi$ agree with the  Bardeen potentials, i.e. $\Phi=\Phi_{gi}$ and $\Psi=\Psi_{gi}$.   

Using \eqref{deltaLambda0} to substitute $\Box \delta_g$ in \eqref{deltaM00},\eqref{deltaMij} and substituing \eqref{deltag} in $\nabla^2 E$, we write down the expressions for the scalar graviton energy and pressure perturbations in this gauge in conformal time
\begin{align}
    \delta \rho_g &=  -\frac{a_5}{4\kappa a^2}\left( \mathscr{H}'_g + 2\mathscr{H}_g\mathscr{H} \right) \delta_g \nonumber \\ &- \frac{a_5}{4\kappa a^2}\mathscr{H}_g\left( \mathscr{H}_g\Phi - \delta'_g \right) ,\label{deltarhogEB}
\\ \nonumber
\\
    \delta p_g &=  \frac{a_5}{4\kappa a^2}\left( \mathscr{H}_g' + 2 \mathscr{H}_g \mathscr{H} \right) \delta_g  \nonumber \\ &- \frac{a_5}{4\kappa a^2}\mathscr{H}_g\left( \mathscr{H}_g\Phi - \delta'_g \right) .\label{deltapgEB}
\end{align}

The 00 equation now reads, using \eqref{deltaG00}
\begin{align}
   \nabla^2 \Phi - 3\mathscr{H}^2 \Phi - 3\mathscr{H}\Phi' = \frac{\kappa a^2}{2}
   \left( \delta \rho + \delta \rho_g \right) .
   \label{eq00EBgauge}
\end{align}

The $0i$ equation can be obtained from \eqref{deltaG0i} and \eqref{deltaM0i} and reads
\begin{equation}
   \partial_i \left( \Phi' + \mathscr{H}\Phi - \frac{a_5}{8}\mathscr{H}_g\delta g \right) = -\frac{\kappa}{2}\frac{a^6}{\sqrt{g}}(\rho + p)(v^i + B_{,i}) .\label{eq0iEBgauge}
\end{equation}

The spatial diagonal equation using \eqref{deltaGij} gives us

\begin{align}
   \Phi'' + \Phi \left( 2\mathscr{H}' + \mathscr{H}^2  \right) + 3\mathscr{H} \Phi' \vphantom{\frac{a^2}{a^2}} = \frac{\kappa a^2}{2} \left( \delta p + \delta p_g \right) .\label{eqiiEBgauge}
\end{align}

As a matter of consistency, the trivial limit $a_5 = 0$ recovers General Relativity.

Regarding density perturbations, for the TDiff sector we can define the following variables using \eqref{deltarhogEB} and \eqref{deltapgEB} and working in conformal time

\begin{equation}
    \delta_{G} \equiv \frac{\delta \rho_g}{\rho_g} = \frac{1}{4}(\omega_g - 1) \delta_g + (\omega_g + 1) \left( \frac{\delta'_g}{\mathscr{H}_g} - \Phi \right) ,\label{gravitoncontrast}
\end{equation}

\begin{equation}
    \delta_P \equiv \frac{\delta p_g}{\rho_g} = \frac{1}{2}\delta_g - ( \omega_g + 1 ) \left( \Phi + \frac{\delta_g}{4} \right) + ( \omega_g + 1 ) \frac{\delta'_g}{\mathscr{H}_g} \; . \label{gpressurecontrast}
\end{equation}

Using Einstein equation (\ref{eq00EBgauge}) we can determine the total density perturbation of the Diff sector, $\delta_\rho$

\begin{align}
   \delta_\rho \equiv \frac{\delta \rho}{\rho} = \frac{2}{3}\left( \frac{\nabla^2 \Phi}{\mathscr{H}^2} - 3\Phi - 3 \frac{\Phi'}{\mathscr{H}} \right) \left( 1 + \frac{\rho_g}{\rho} \right) - \frac{\rho_g}{\rho} \delta_G .
\end{align}
when $\delta_G$ is calculated with (\ref{gravitoncontrast}). In the tracker background case, using \eqref{trackerrho} and \eqref{friedmanntrack} we obtain
\begin{align}
    \frac{\delta \rho}{\rho} &= \frac{2}{3}\frac{1}{1-3a_5(\omega + 1)}\left( \frac{\nabla^2 \Phi}{\mathscr{H}^2} - 3\Phi - 3 \frac{\Phi'}{\mathscr{H}} \right) \nonumber \\ &- \frac{3a_5(\omega + 1)}{1-3a_5(\omega + 1)} \delta_G  .\label{deltarhocontrast}
\end{align}

\section{Metric perturbations solutions}

In this section, we will analyze the behavior of
perturbations around some of the background solutions discussed above,  in particular, around the GR background with $\mathcal{H}_g = 0$, around  the tracker solution, which, as we will see, will  provide interesting new phenomenology compared to GR, and around the TDiff dominated attractors. 

\subsection{GR solution $\mathcal{H}_g = 0$}

In the GR background ($\mathcal{H}_g = 0$) the equations reduce to
\begin{equation}
    \delta G^\mu_{\phantom{a} \nu} = \kappa \delta T^\mu_{\phantom{a}\nu} + \frac{1}{2}a_5 \Box_0 \delta_g \delta^\mu_{\phantom{a} \nu} ,
\end{equation}
\begin{equation}
    \Box_0 \delta_g = \frac{\kappa}{a_5\sqrt{g_0}}\delta \lambda_0  .
\end{equation}
Furthermore, \eqref{Mcons} simplifies to
\begin{equation}
    \partial_\mu ( \Box_0 \delta_g) = 0 ,\label{dg_conservation}
\end{equation}
in agreement with $\delta \lambda_0$ being constant in \eqref{deltaLambda0Hg0}. This means that the equations agree with those of General Relativity  plus a constant term $\Box_0 \delta_g$, which will contribute as a zero mode, thus not affecting the perturbations. This result is gauge independent although it has been showed in the $\dot E - B = 0$ gauge, as we will show  below.

\subsection{Tracker regime}
Another interesting solution can be obtained when $\rho_g$ tracks the energy density $\rho$. For a barotropic fluid with $c_s^2 = \omega$, we combine (\ref{eq00EBgauge}) and (\ref{eqiiEBgauge})  to get (in conformal time) in Fourier space
\begin{equation}
    \zeta' + \frac{2\omega k^2 \Phi}{3(1 + \omega)\mathscr{H}}  = - \kappa a^2\frac{\omega \delta \rho_g - \delta p_g}{3(1 + \omega)\mathscr{H}} \; .\label{zetatrackerbarotropic}
\end{equation}
This equation can be expressed in terms of $\Phi$ and $\delta_g$. Thus  in Fourier space (\ref{deltaLambda0tracker}) reads for $k^2 \neq 0$
\begin{align}
     &\delta_g'' + 2\mathscr{H}\delta_g' + k^2 \delta_g  - 9(\omega + 1)(\omega - 1)\mathscr{H}^2\left( \frac{\delta_g}{2} - 2\Phi \right) \nonumber \\ 
     &- 24(\omega + 1)\mathscr{H} \Phi' = 0 ,\label{dgppeqtracker}
\end{align}
so that using this equation, we can write \eqref{zetatrackerbarotropic}
\begin{align}
    &\Phi'' + 3(1 + \omega)\mathscr{H}\Phi' + \omega k^2 \Phi \nonumber \\ &= - \frac{3a_5}{8}(\omega + 1)(\omega - 1) \mathscr{H} \Big[ 2\delta_g' + 3(\omega + 1)\mathscr{H}(\delta_g - 4\Phi) \Big] .\label{phippeqtracker}
\end{align}

Combined with (\ref{dgppeqtracker}) we have a closed system of differential equations. In the following, we will analyze the behaviour of the perturbations 
both in the super-Hubble and sub-Hubble regimes and compare with 
the standard evolution in General Relativity corresponding to the $a_5=0$ limit.

\subsubsection{Super-Hubble tracker regime}

First, for super-Hubble modes $k \ll \mathscr{H}$ we can reduce the order via $\Phi' = \mathscr{H}x$, $\delta_g' = \mathscr{H}y$ to get

\begin{equation}
    \begin{pmatrix}
        x \\ y \\ \Phi \\ \delta_g
    \end{pmatrix}' = \mathscr{H}A\begin{pmatrix}
        x \\ y \\ \Phi \\ \delta_g
    \end{pmatrix} \; ,
\end{equation}
where the matrix of constant coefficients is
\begin{widetext}
    \begin{equation}
    A = \begin{pmatrix}
        -\frac{1}{2}(5+3\omega) & - \frac{3}{4}a_5(\omega + 1)(\omega - 1) & \frac{9}{2}a_5(\omega + 1)^2(\omega - 1) & - \frac{9}{8}a_5(\omega + 1)^2(\omega - 1) \\ 24(\omega + 1) & \frac{3}{2}(\omega - 1) & -18(\omega + 1)(\omega - 1) & \frac{9}{2}(\omega + 1)(\omega - 1) \\ 1 & 0 & 0 & 0 \\ 0 & 1 & 0 & 0
    \end{pmatrix} \; ,
\end{equation}
\end{widetext}
where $a_5$ is bounded by (\ref{a5tracklimits}), and we restrict ourselves to the region $-1 < \omega <   1$. The general solution can be written as
\begin{align}
    \Phi &= c_1 + c_2 \left(k\eta\right)^{-\frac{5+3\omega}{1 + 3\omega}} + c_3 a_5 \left(k\eta\right)^{\alpha-\beta} + c_4 a_5 \left(k\eta\right)^{\alpha+\beta} ,\\
    \delta_g &= 4c_1 - 6(\omega + 1)c_2 \left(k\eta\right)^{-\frac{5+3\omega}{1 + 3\omega}} + \hat{c}_3 \left(k\eta\right)^{\alpha-\beta} \nonumber \\
    &+ \hat{c}_4 \left(k\eta\right)^{\alpha+\beta} ,\label{Phisuper}
\end{align}
where
\begin{align}
    \alpha=\frac{3\omega - 3}{6\omega+2} ,
\end{align}
and
\begin{align}
    \beta=\frac{3}{2}\frac{\sqrt{(\omega - 1)( 9\omega + 7 - 24a_5(\omega + 1)^2 )}}{1+3\omega} ,
\end{align}
with
\begin{equation}
    \frac{\hat{c}_3}{c_3} = -\frac{\hat{c}_4}{c_4} = \frac{8}{27} \frac{(1 + 3\omega)}{(\omega + 1)(\omega - 1)}\beta .
\end{equation}
The modes show oscillations if
\begin{equation}
    a_5 <  \frac{9\omega + 7}{24(\omega + 1)^2} ,
\end{equation}
which is between $a_5 = 0$ and the upper limit (\ref{a5tracklimits}). Thus, in particular, we see that the oscillatory behaviour is present for small $a_5$. 

If $a_5$ saturates the inequality, then $\beta=0$ and the $c_3$ and $c_4$ modes are degenerate so that the matrix is non-diagonalizable. The solution in this case reads
\begin{align}
    \Phi = c_1 + c_2 \left(k\eta\right)^{-\frac{5+3\omega}{1 + 3\omega}} + c_3 a_5\left(k\eta\right)^{\alpha} + c_4 a_5 \left(k\eta\right)^{\alpha}\ln{|k\eta|} .
\end{align}
In all the previous cases and for $\omega > - \frac{1}{3}$, which implies that the background is decelerating, the exponents (or their real part in case they are complex) are all negative, which means that there are no growing super-Hubble modes and the constant mode $c_1$ dominates at late times. 

As a matter of fact, the first two modes proportional to $c_1$ and $c_2$, respectively, are adiabatic modes and agree with the behavior in General Relativity.  The other two modes proportional to $c_3$ and $c_4$ are isocurvature modes associated with the TDiff field. Indeed, 
imposing the adiabatic conditions \cite{malquarti2002perturbationscalar}
\begin{equation}
 \frac{\delta_\rho}{\omega + 1} = \frac{\delta_G}{\omega_g + 1}  = \frac{\delta_P}{{c_{a}}_g^2(\omega_g + 1)} ,
\end{equation}
since in the tracker regime we have ${c_{a}}_g^2 = \omega_g = \omega$ and using \eqref{gravitoncontrast},\eqref{gpressurecontrast} and \eqref{deltarhocontrast}, we find the following constraints
\begin{equation}
   \frac{1}{6\mathscr{H}} \left( \delta_g' + 12\Phi' \right) +  \left( \frac{\delta_g}{4} - \Phi \right)(\omega - 1)  = -\frac{2}{3}\frac{k^2 \Phi}{\mathscr{H}^2} \simeq 0 ,\label{adiabatic_constraint1}
\end{equation}

\begin{equation}
    (\omega + 1)(\omega - 1) \left(\frac{\delta_g}{4} - \Phi \right)  + (\omega - 1)\frac{ \delta_g'}{6\mathscr{H}} = 0 .\label{adiabatic_constraint2}
\end{equation}
The solutions are precisely the $c_1$ and $c_2$ modes which were the adiabatic modes in GR. In fact, those modes make the curvature perturbation constant.
Indeed, evaluated on the previous solutions, the curvature perturbation reads
\begin{align}
    \zeta = &c_1\frac{5 + 3\omega}{3(1+\omega)}  + c_3 a_5\frac{7+ 9 \omega - 2(1+3\omega)\beta}{6(\omega + 1)}(k\eta)^{\alpha - \beta} \nonumber \\ + &c_4 a_5\frac{7+ 9 \omega + 2(1+3\omega)\beta}{6(\omega + 1)}(k\eta)^{\alpha + \beta} .
\end{align} 
Alternatively, substituting \eqref{gravitoncontrast} and \eqref{gpressurecontrast} in (\ref{zetatrackerbarotropic}) we find 
\begin{align}
    \zeta' \simeq \frac{a_5}{2} \left( 6\mathscr{H}(\omega + 1)(\omega - 1) \left( \Phi - \frac{\delta_g}{4} \right)  -(\omega - 1)\delta_g' \vphantom{\frac{a^2}{b^2}} \right) ,
\end{align}
which  implies $\zeta=$const. using \eqref{adiabatic_constraint2}.

Choosing the constant mode $c_1$ which dominates at late times, we find that
\begin{equation}
    \Phi - \frac{\delta_g}{4} = \Phi' = \delta_g' = 0 ,
\end{equation}
and using $\Phi' = 0$ with $k^2 \mathscr{H}^{-2} \ll 1$ and $\delta_\rho = \delta_G$ on (\ref{deltarhocontrast}), we find
\begin{equation}
     \delta_G = \frac{\delta_P}{\omega} = \delta_\rho = - 2 \Phi = \text{const} ,
\end{equation}
which matches the standard behaviour of adiabatic super-Hubble perturbations in GR. This is similar to the tracker regime of scalar fields with power-law potentials studied in \cite{malquarti2002perturbationscalar}, where they found the two GR adiabatic modes with the same evolution and two isocurvature modes related to the field.

\subsubsection{Sub-Hubble tracker regime}

For sub-Hubble modes, we look for solutions  using the WKB  expansion
\begin{equation}
    \Phi_k = \big[A(\eta) + \epsilon B(\eta) +\dots\big]e^{-i\theta(\eta)/\epsilon} ,\label{wkbansatz}
\end{equation}
where the dummy expansion parameter $\epsilon$ is introduced to keep track of the different adiabatic orders. Thus, substituting this expansion into \eqref{dgppeqtracker} and \eqref{phippeqtracker} and expanding to next-to-leading adiabatic order,  we find a combination of four different modes.  Two of them are associated to the ordinary matter and propagate with speed $c_s=\sqrt{\omega}$ and the other two are associated to the scalar graviton modes propagating with $c_s=1$, as expected for a scalar field. The general solution for $0 < \omega < 1$ is
\begin{align}
  \Phi_k  &= \left(k\eta\right)^{-3\frac{\omega + 1}{1 + 3 \omega}} \left[ \vphantom{\frac{a^2}{b^2}} \left( c_1  + \frac{c_2 (5 \omega +3)}{2k\eta\sqrt{\omega}(\omega -1)}\right) \cos \left(k\eta\sqrt{\omega }\right) \right. \nonumber \\ &\left. + \left(c_2  - \frac{c_1 (5 \omega +3)}{2k\eta\sqrt{\omega}(\omega -1)}\right) \sin \left(k\eta\sqrt{\omega }\right) \right. \nonumber \\ &\left. + \frac{3a_5 (\omega + 1)}{2(1+3\omega)} \big( c_3 \sin{(k\eta)} - c_4 \cos{(k\eta)} \big) \vphantom{\frac{a^2}{b^2}} \right] , \label{subHubblephi}
\end{align}
and
\begin{align}
    {\delta_g}_k &= (k\eta) ^{-3\frac{\omega + 1}{1+3\omega}} \left[\frac{48 \sqrt{\omega } (\omega +1)}{k\eta(\omega -1) (1 + 3 \omega )}\big(c_1 \sin \left(k\eta  \sqrt{\omega }\right) \right.  \nonumber \\ 
   &-  \left. c_2 \cos \left(k\eta  \sqrt{\omega }\big) \right) \right. \nonumber \\ &\left. +   (c_3 k\eta +c_4) \cos \left(k\eta  \right)+  (c_4 k\eta -c_3) \sin \left(k\eta \right) \vphantom{\frac{1^2}{1^2}} \right] .\label{subHubbledg}
\end{align}

Notice that for  non-relativistic matter with $\omega = 0$, \eqref{subHubblephi} and \eqref{subHubbledg} are not well defined because \eqref{phippeqtracker} has  no oscillatory solutions, although  \eqref{dgppeqtracker} does. We need a combined ansatz for a first WKB term and a second non-oscillatory part
\begin{equation}
    \Phi = \left(A(\eta) + B(\eta) \right)e^{-ik\omega \eta} + C(\eta) .\label{matter_ansatz}
\end{equation}
Let us now explore  different particular examples.  \\

{\textbf{Non-relativistic matter ($\omega = 0$)}} \\

In this case, \eqref{a5tracklimits} requires $0<a_5<1/3$ in order for the tracker solution to exist. The solution obtained with the \eqref{matter_ansatz} has the particular form
\begin{align}
    \Phi_k &= c_1 {(k\eta)}^{\frac{-5+\sqrt{25-72a_5}}{2}} + c_2 {(k\eta)}^{\frac{-5-\sqrt{25-72a_5}}{2}} \nonumber \\ 
    &+ \frac{3a_5}{2(k\eta)^3}\left( c_3 \sin{\left( k\eta \right)} - c_4 \cos{\left( k\eta  \right)} \right) ,\label{phimatter}
\end{align}
this solution recovers the standard GR's solutions in the $a_5 = 0$ limit, where $c_1$ is the constant mode. Notice however that for $a_5\neq 0$, there is no constant mode solution. 

For $\delta_g$ we have
\begin{align}
    {\delta_g}_k = \frac{\hat{c}_1}{(k\eta)^2} {(k\eta)}^{\frac{-5+\sqrt{25-72a_5}}{2}} + \frac{\hat{c}_2}{(k\eta)^2} {(k\eta)}^{\frac{-5-\sqrt{25-72a_5}}{2}} \nonumber \\ + \left(\frac{1}{k\eta}\right)^3 \left( (k\eta c_4 - c_3) \sin{\left( k\eta \right)} + (k\eta c_3 + c_4) \cos{\left( k\eta  \right)} \right) ,\label{dgmatter}
\end{align}
where 
\begin{align}
    \hat{c}_1 &= 24\left(\sqrt{25-72a_5}-2\right)c_1 ,\\
    \hat{c}_2 &= -24\left( \sqrt{25-72a_5} + 2 \right) c_2 .
\end{align}
Notice that the oscillatory modes $c_3$ and $c_4$
associated to the scalar graviton dominate at late times in $\delta_g$. 

On the other hand, for the matter energy density contrast 
\eqref{deltarhocontrast} the dominant mode at late times is again the $c_1$ mode 
\begin{equation}
    \frac{\delta \rho}{\rho} \simeq -\frac{c_1 (k\eta)^{-\frac{1}{2} + \frac{\sqrt{25 -72a_5}}{2}}}{6(1-3a_5)} \; .
\end{equation}
Again, we can see that in the GR limit $a_5=0$, we recover the standard behaviour for the growth of 
matter density perturbations $\delta \rho/\rho \propto a$ in the matter era. 
However for $a_5\neq 0$, the growth
is suppressed compared to GR. As a matter of fact
in the $a_5=1/3$ limit, matter perturbations
get frozen.

The dominant modes at late time for the scalar graviton energy density constrast \eqref{gravitoncontrast} are
\begin{align}
    \frac{\delta \rho_g}{\rho_g} &\simeq -c_1 (k\eta)^{ - \frac{5}{2} + \frac{\sqrt{25-72a_5}}{2} }  + \frac{1}{12k\eta}\left(c_4 \cos{k\eta} - c_3 \sin{k\eta}  \right) .
\end{align}
Thus, for $0<a_5<2/9$ the $c_1$ term dominates, whereas for $2/9<a_5<1/3$ the oscillatory terms $c_3$ and $c_4$ dominate. \\

\textbf{Ultra-relativistic matter ($\omega = \frac{1}{3}$)}\\

In this case, \eqref{a5tracklimits} requires $0<a_5<1/4$ in order for the tracker solution to exist. The corresponding  solutions read
\begin{align}
    \Phi_k &= \frac{1}{(k\eta)^2} \left( \vphantom{\frac{1^2}{1^2}} \left( c_1 - \frac{7\sqrt{3}}{2k\eta}c_2 \right)\cos{ \left( \frac{k\eta}{\sqrt{3}}  \right) } \right. \nonumber \\& +\left.\left( c_2 + \frac{7\sqrt{3}}{2k\eta}c_1  \right) \sin{ \left( \frac{k\eta}{\sqrt{3}}  \right) } \right. \nonumber \\ &\left. + a_5 \left( c_3 \sin{ \left( k\eta \right) } - c_4 \cos{ \left( k\eta  \right) } \right) \vphantom{\frac{1^2}{1^2}} \right) .\label{Phirad}
\end{align}

The amplitude of the four modes decreases as $\eta^{-2}$. The $c_1$ and $c_2$ modes exactly agree with those of GR. However,  depending on the initial conditions, the new $c_3$ and $c_4$ modes could modify the standard evolution of metric perturbations during radiation domination. In general, small values of $a_5$ helps to tune down the amplitude of these TDiff modes.

On the other hand, the metric determinant perturbations evolve as
\begin{align}
    {\delta_g}_k &= \left(  \frac{1}{k\eta} \right)^2 \left( \vphantom{\frac{1^2}{1^2}} \frac{16 \sqrt{3}}{k\eta}\left( c_2 \cos{ \left( \frac{k\eta}{\sqrt{3}} \right) } - c_1 \sin{ \left( \frac{k\eta}{\sqrt{3}} \right) }\right) \right. \nonumber \\ &\left. + \left( c_4 k\eta  - c_3 \right)\sin{ \left( k\eta \right) } + \left( c_3 k\eta + c_4 \right) \cos{ \left( k\eta \right) } \vphantom{\frac{1^2}{1^2}} \right) .
\end{align}

For the radiation  energy density contrast we find that at late times
\begin{equation}
    \frac{\delta \rho}{\rho} \simeq  - \frac{2}{3(1-4a_5)}\left(c_1\cos{\left(\frac{k\eta}{\sqrt{3}} \right)} + c_2\sin{\left(\frac{k\eta}{\sqrt{3}} \right)} \right) ,
\end{equation}
as the TDiff terms are suppressed as  $a_5(k\eta)^{-2}$. This means that at late times,  radiation perturbations behave as in GR for $0<a_5<1/4$. 

Finally, the scalar graviton energy density contrast 
oscillates with constant amplitude at late times, i.e. 
\begin{equation}
    \frac{\delta \rho_g}{\rho_g} \simeq  \frac{c_4\cos{k\eta} - c_3\sin{k\eta}}{6} ,
\end{equation}
since the $c_1$ and $c_2$ modes are suppressed by $(k\eta)^{-2}$.

\subsection{TDiff dominated attractors}

We will analyze the TDiff dominated solution (\ref{vacuum_back}) in which the material density $\rho$ associated with Diff fields is negligible compared to the 
scalar graviton energy density $\rho_g$. Thus, let us write down $\delta_g$ as a function of the metric potential and its derivatives using \eqref{eq00EBgauge} and \eqref{eqiiEBgauge}. As $\delta_g$ appears with first derivatives in \eqref{eq00EBgauge}, we can substitute it and write down a third order equation for $\Phi$, which is in agreement with the existence of three degrees of freedom in the exponential quintessence field case found in \cite{bartolo2004perturbations}
\begin{align}
    &\Phi''' + \frac{11+9\omega_g}{1+3\omega_g}\frac{\Phi''}{\eta} + \frac{24(\omega_g + 1)}{(1+3\omega_g)^2}\frac{\Phi'}{\eta^2} \nonumber \\ &- \nabla^2 \left(\Phi' + \frac{5+3\omega_g}{1+3\omega_g}\frac{\Phi}{\eta}\right) = 0 . \label{vacuumpertequation}
\end{align}
In addition, we have the following equation that comes from \eqref{deltarhogEB} and \eqref{deltapgEB}
\begin{align}
    \delta \rho_g - \delta p_g = \frac{3}{2\kappa a^2} (\omega_g - 1) \mathscr{H}^2\delta_g ,
\end{align}
which can be used, substituing \eqref{eq00EBgauge} and \eqref{eqiiEBgauge} to solve for $\delta_g$
\begin{equation}
    \Phi'' + 6\mathscr{H}\Phi' + \left( 2\mathscr{H}' + 4\mathscr{H}^2  \right) \Phi - \nabla^2 \Phi = -\frac{3}{4} (\omega_g - 1) \mathscr{H}^2\delta_g .
\end{equation}

On the other hand, in this case it is possible to  calculate the entropy perturbation given by 
\begin{equation}
    \delta p_g = c_{ag}^2 \delta \rho_g + \sigma \delta S ,
\end{equation}
where, according to \eqref{adiabatic_speed_tdiff}, for the TDiff attractor, $c_{ag}^2 = \omega_g$. Using \eqref{deltarhogEB} and \eqref{deltapgEB} we can explicitly write
\begin{align}
    \sigma \delta S &= -3\frac{\omega_g + 1}{4\kappa a^2}(\omega_g - 1)\mathscr{H}^2 \delta_g \nonumber \\ &+ \frac{\omega_g - 1}{2\kappa a^2}\mathscr{H}\left( 6(\omega_g + 1)\mathscr{H}\Phi - \delta_g' \right) .
\end{align}
 Finally, in this case the scalar graviton energy density contrast \eqref{gravitoncontrast} reads
\begin{equation}
    \delta_G = \frac{1}{4}(\omega_g - 1) \delta_g - (\omega_g + 1)\Phi + \frac{\delta_g'}{6\mathscr{H}} .
\end{equation}

We now solve these equations explicitly in the sub-Hubble and supper-Hubble regimes

\subsubsection{Super-Hubble TDiff attractors}
In this case, the metric potentials behave as
\begin{equation}
    \Phi_k = c_1 + c_2 \left(k \eta\right)^{-\frac{5+3\omega_g}{1+3\omega_g}} + c_3 \left(k \eta\right)^{3\frac{\omega_g - 1}{1 + 3\omega}} ,
\end{equation}
\begin{equation}
    \delta_g = 4c_1 - 6(\omega_g + 1)c_2 \left(k \eta\right)^{-\frac{5+3\omega_g}{1+3\omega_g}} -4 c_3 \left(k \eta\right)^{3\frac{\omega_g - 1}{1+3\omega_g}} .
\end{equation}

The first two degrees of freedom are the GR adiabatic modes, and $c_3$ is the isocurvature mode of the energy perturbation with the pressure perturbation. The curvature perturbation is
\begin{equation}
    \zeta = \frac{5+3\omega_g}{3(\omega_g + 1)}c_1 + \frac{2(1+3\omega_g)}{3(\omega_g + 1)}c_3 \left(k \eta\right)^{3\frac{\omega_g-1}{1+3\omega_g}} ,
\end{equation}
which as expected is constant for the $c_1$ and $c_2$ adiabatic modes. The entropy perturbation is just given by the $c_3$ mode as
\begin{equation}
    \kappa a^2 \sigma \delta S = 12\frac{\omega_g - 1}{1+3\omega_g} k^2 c_3 \left(k\eta\right)^{-\frac{5+3\omega_g}{1+3\omega_g}} .
\end{equation}
 The energy contrast reads
\begin{equation}
    \delta_G = -2c_1 + \left(k\eta\right)^{-\frac{5+3\omega_g}{1+3\omega_g}}\left( 3(\omega_g + 1)c_2 + (1-3\omega_g)c_3\left(k\eta\right)^2 \right) .
\end{equation}

\subsubsection{Sub-Hubble TDiff attractors} 

In this case, it is possible to find explicit solutions of  \eqref{vacuumpertequation}. Thus, to leading order in the sub-Hubble approximation we find:\\

\textbf{TDiff attractor with ($\omega_g = 0, \; a_5 = \frac{1}{3}$)}.\\

The solution is
\begin{align}
    \Phi_k &= \frac{c_1}{(k\eta)^5} + \frac{c_2}{(k\eta)^3}\cos{k\eta} + \frac{c_3}{(k\eta)^3}\sin{k\eta} ,\\ \delta_g &= \frac{c_1}{3(\omega_g - 1)(k\eta)^3} + \frac{2(c_2\cos{k\eta}-c_3\sin{k\eta})}{(\omega_g - 1)(k\eta)^2} .
\end{align}
Note that the $c_2$ and $c_3$ modes related to the TDiff field  dominate at late times compared to the non-oscillatory $c_1$ term. The curvature perturbation and the entropy perturbation are
\begin{align}
    \zeta &= \frac{c_2 \cos{k\eta}-c_3\sin{k\eta}}{3(k\eta)^2} ,\\ \kappa a^2 \sigma \delta S &= \frac{2k^2}{(k\eta)^3}\left( c_2 \sin{k\eta} - c_3\cos{k\eta} \right) .
\end{align}
They do not depend on $c_1$ at any order.

Finally, the density contrast reads
\begin{align}
    \delta_G = - \frac{c_1}{6(k\eta)^3} - \frac{c_2\sin{k\eta} + c_3\cos{k\eta}}{6k\eta} \; .
\end{align}
\\
 \textbf{TDiff attractor with ($\omega_g = \frac{1}{3}, a_5 = \frac{1}{4}$)}\\

The metric potentials read
\begin{align}
    \Phi_k &= \frac{c_1}{(k\eta)^3} + \frac{c_2\cos{k\eta} + c_3\sin{k\eta}}{(k\eta)^2} ,\\ \delta_g &= \frac{2c_1}{k\eta} - \frac{4\left( c_2\sin{k\eta} - c_3\cos{k\eta} \right)}{k\eta} .
\end{align}
The curvature perturbation and the entropy perturbation read
\begin{align}
    \zeta &= \frac{c_3 \cos{k\eta} - c_2 \sin{k\eta}}{2k\eta} \; ,\\ \kappa a^2 \sigma \delta S &= - \frac{4k^2}{(k\eta)^2}\left( c_2 \cos{k\eta} + c_3 \sin{k\eta} \right) ,
\end{align}
and the density contrast is given by
\begin{align}
    \delta_G = -\frac{2}{3}\left( \frac{c_1}{k\eta} + c_2\cos{k\eta} + c_3\sin{k\eta} \right) .
\end{align}

\section{Slow-roll inflation}

\subsection{Background results}

For inflaton models,  the expansion of the universe is driven 
during inflation by the potential energy of the scalar inflaton field whose action can be written as
\begin{align}
    S_\phi = \int \dd^4x \sqrt{g} \left( \frac{1}{2}g^{\mu \nu}\partial_\mu \phi \partial_\nu \phi - V(\phi) \right) .
    \label{scalarfield}
\end{align}
The corresponding equation of motion in conformal time reads
\begin{equation}
    \phi_0'' + 2\mathscr{H}\phi_0' + V' = 0 .
\end{equation}
The expressions for the energy density and pressure are 
\begin{align}
    \rho_\phi &= \frac{1}{2}\frac{\phi_0^{'2}}{a^2} + V(\phi) ,\\ 
    p_\phi &= \frac{1}{2}\frac{\phi_0^{'2}}{a^2} - V(\phi) ,
\end{align} 
and the equation of state is
\begin{align}
    \omega_\phi = \frac{p_\phi}{\rho_\phi} .
\end{align}
Thus, the Friedmann equations \eqref{Fried_mod} and \eqref{Hp} read
\begin{align}
  \mathscr{H}^2 = \frac{\kappa}{3}a^2(\rho_\phi+\rho_g)  , 
\end{align}
and 
\begin{align}
  \mathscr{H}'- \mathscr{H}^2 = -\frac{\kappa}{2}a^2((\rho_\phi+p_\phi)+(\rho_g+p_g)) .
\end{align}

The conditions for the inflaton field to be in the inflationary regime can be written in terms of the slow-roll parameters 
\begin{align}
    \epsilon &= 1 + \left( \frac{1}{\mathscr{H}} \right)' = \frac{3((\rho_\phi+p_\phi)+(\rho_g+p_g))}{2(\rho_\phi+\rho_g)}\label{eps} \; ,\\ \delta &= 1 - \frac{\phi_0''}{\mathscr{H}\phi_0'} \; ,\label{delta} 
\end{align}
as $\epsilon, \vert \delta\vert\ll 1$. The slow-roll parameters can be seen to be constant to first order in the slow-roll approximation, so that integrating the $\epsilon$ parameter  we obtain
\begin{align}
    \mathscr{H} &\simeq - \frac{1}{(1-\epsilon)\eta} \; ,\\ a(\eta) &\simeq (-H_I \eta)^{-(1+\epsilon)} \; ,
\end{align}
with $H_I$ constant. In addition, in this case, the inflaton equation of state reads
\begin{align}
\omega_\phi \simeq - 1 + \frac{2}{3}\epsilon ,
\end{align}
which can be considered as a constant to first order in the slow-roll approximation. We can also write to first order in the slow-roll approximation
\begin{align}
 -(\mathscr{H}^2 + \mathscr{H}') = -\frac{2}{\eta^2}\left( 1 + \frac{3}{2}\epsilon \right) .
 \label{slowrollH'H}
\end{align}

For the GR background solutions discussed above with $\rho_g=p_g=0$, we trivially recover the standard expressions for the slow-roll parameters in terms of the inflaton potential 
\begin{align}
    \epsilon&= \frac{1}{2\kappa}\left(\frac{V'}{V}\right)^2 ,\label{epsV}\\
    \delta&= \frac{V''}{\kappa V}-\epsilon .\label{deltaV}
\end{align}

On the other hand, the tracker regime in which $w_g=w_\phi$ can be achieved provided $0<a_5<1/(2\epsilon)$ according to  \eqref{a5tracklimits}. In this case, the ratio of energy densities is given by \eqref{trackerrho}
\begin{equation}
    \frac{\rho_g}{\rho_\phi} = \frac{2a_5 \epsilon}{1 - 2a_5 \epsilon} \; ,
\end{equation}
so that defining $\rho_{tot}=\rho_\phi+\rho_g$ and 
$p_{tot}=p_\phi+p_g$, we have to first order in the slow-roll approximation
\begin{align}
\rho_{tot}&=(1+2a_5\epsilon)\rho_\phi ,\\
p_{tot}&=  (1+2a_5\epsilon)p_\phi .
\end{align}
The corresponding Friedmann equation reads
\begin{align}
    \mathscr{H}^2 = \frac{\kappa}{3}a^2\left(1+2a_5\epsilon\right)\rho_\phi ,
\end{align}
and the expression for $\mathscr{H}_g$ is
\begin{equation}
    \mathscr{H}_g = 4\epsilon \mathscr{H} .\label{Hinfltrack}
\end{equation}
On the other hand, 
\begin{align}
\rho_{tot}+p_{tot}= (1+2a_5\epsilon) (\rho_{\phi}+p_{\phi})=(1+2a_5\epsilon) \frac{\phi'^2}{a^2} \; .
\end{align}
Thus, we obtain from \eqref{eps}
\begin{align}
\epsilon = \frac{3(\rho_\phi+p_\phi)}{2\rho_\phi} \; ,
\end{align}
and therefore expressions \eqref{epsV}
and \eqref{deltaV} are also valid for tracker solutions. 

\subsection{Quadratic action}

In order to obtain the evolution of perturbations 
during inflation, we will follow a different approach from the perfect fluid case discussed before. Thus, we will build the quadratic action for
perturbations which will allow us also to quantize them and obtain the corresponding primordial power spectra.

Let us then consider the general quadratic action obtained from \eqref{Tdiff_action}  
\begin{align}
    S^{(2)} = -\frac{1}{2\kappa}\int \dd^4x \delta^2 \left \{\ \sqrt{g}\left(R + \mathcal{L}_{\text{Tdiff}} - 2\kappa\mathcal{L}_{\phi} \right) \right\}. \label{2orderaction}
\end{align}
Working with the general perturbed metric in \eqref{pertmetric}, we find that the Fourier modes with $k^2\neq 0$ of the $B$ perturbation appear as Lagrange multipliers, imposing the constraint
\begin{align}
    {\delta_g}_{\textbf{k}} = \frac{8\mathscr{H}}{a_5\mathscr{H}_g - 4\mathscr{H}}\left( \frac{\Psi_{\textbf{k}}'}{\mathscr{H}} + 3\Psi_{\textbf{k}} - \frac{\kappa \phi'}{2\mathscr{H}}\delta\phi_{\textbf{k}} + k^2 E_{\textbf{k}} \right) .\label{Bconstraint}
\end{align}
Introducing this constraint back into the action, the $B_{\textbf{k}}$ and ${\delta_g}_{\textbf{k}}$ are eliminated from the action. The three remaining perturbations $\Psi_k,E_k$ and $\delta \phi_k$ are 
however degenerate, in such a way that the action only described two physical degrees of freedom which can be written in terms of the normalized gauge invariant Mukhanov-Sasaki variables 
introduced above, i.e.
\begin{align}
    u_{\textbf{k}} = a \pi_{\textbf{k}} ,\label{mukhdef}
\end{align}
and
\begin{align}
    v_{\textbf{k}} = a \frac{4\mathscr{H}}{a_5 \mathscr{H}_g - 4\mathscr{H}}\sqrt{\frac{a_5}{\kappa}} \sigma_{\textbf{k}} ,\label{vdef}
\end{align}
where $\pi$ is the Mukhanov-Sasaki variable given
in \eqref{pivar} and $\sigma$ is the new TDiff mode defined in \eqref{sigmavar}. The action for each Fourier mode reads
\begin{align}
    S^{(2)}_{\textbf{k}} &=  \int \dd\eta \left( \vphantom{\frac{a^2}{b^2}} 
 u'_{\textbf{k}} u'_{-\textbf{k}} + v'_{\textbf{k}} v'_{-\textbf{k}}  - \left(k^2 + m_u^2 \right) u_{\textbf{k}} u_{-\textbf{k}} \right. \nonumber \\ &\left.  - \left( k^2 + m_v^2 \right) v_{\textbf{k}} v_{-\textbf{k}}  - \lambda_{uv} \left(  u_{\textbf{k}} v_{-\textbf{k}} +  v_{\textbf{k}} u_{-\textbf{k}} \right ) \vphantom{\frac{a^2}{b^2}} \right) ,
    \label{gaugeinv_action}
\end{align} 
where the masses and the couplings are
\begin{align}
    m_u^2 = &- \frac{z''}{z} + \frac{3}{2}\frac{\mathscr{H}_g}{\mathscr{H}}\left( \mathscr{H}^2 - \frac{\kappa}{6}\phi_0^{'2} - \frac{\kappa}{3}a^2 V \right)  \\ &+ \frac{a_5}{8}\mathscr{H}_g^2 \left( \frac{\kappa \phi^{'2}_0}{\mathscr{H}^2} - 6 - \frac{\mathscr{H}_g}{2\mathscr{H}} + \frac{a_5}{4}\frac{\mathscr{H}_g^2}{\mathscr{H}^2} - \frac{2a^2 V'}{\mathscr{H}\phi_0'} \right) ,\nonumber
\end{align} 
with 
    \begin{align}
    z = \frac{a \phi_0'}{\mathscr{H}} ,\label{z}
\end{align} 
so that
\begin{align}
    \frac{z'}{z} &= - ( 1 + 2\epsilon - \delta )\frac{1}{\eta} ,\label{zp} \\ \frac{z''}{z} &= ( 2 + 6 \epsilon - 3 \delta )\frac{1}{\eta^{2}} ,\label{zpp}
\end{align}  and the $v$ field mass is
\begin{align}
   m^2_v = \; &3\left( \frac{1}{a_5} - \frac{\mathscr{H}_g}{\mathscr{H}} \right)\left( \mathscr{H}^2 - \frac{\kappa}{6}\phi_0^{'2} - \frac{\kappa}{3}a^2 V \right) \nonumber \\ &- \frac{a_5}{8}\mathscr{H}_g^2 \left( \frac{a_5}{4}\frac{\mathscr{H}_g^2}{\mathscr{H}^2} + \frac{\kappa\phi_0^{'2}}{\mathscr{H}^2} - \frac{\mathscr{H}_g}{\mathscr{H}} - 6 + \frac{1}{a_5} \right) \nonumber \\ &- \left( \mathscr{H}' + \mathscr{H}^2 \right) .
\end{align} 
Both modes are coupled by the following term
\begin{align}
    \lambda_{uv} = &-\frac{3\phi_0'}{\mathscr{H}}\sqrt{\frac{\kappa}{a_5}} \left( \mathscr{H}^2 - \frac{\kappa}{6}\phi_0^{'2} - \frac{\kappa}{3}a^2 V \right) \nonumber \\ &+\frac{\sqrt{\kappa a_5}} {2}\left( 3\mathscr{H}_g\phi_0' + \frac{1}{4}\mathscr{H}_g\phi_0' \frac{\mathscr{H}_g}{\mathscr{H}} \right. \nonumber \\ & \left. - \frac{1}{2}\frac{\kappa \phi_0^{'2}}{\mathscr{H}^2} \mathscr{H}_g\phi_0'  + a^2 V' \frac{\mathscr{H}_g}{\mathscr{H}} \right) - \frac{1}{16}\sqrt{\kappa a_5^3}\frac{\mathscr{H}_g^2}{\mathscr{H}^2} \mathscr{H}_g \phi_0'  .
\end{align}
It can be shown that all the perturbations ($\delta_g$,$\Psi$,$E$,$B$,$\delta \phi$) can indeed be written in terms of $(u,v)$ functions up to a gauge transformation. Indeed, before eliminating $(B,\delta_g)$ from the quadratic action, $B$ can be expressed using the equation for $\delta_g''$ as
\begin{align}
    B_{\textbf{k}} &= \frac{\sqrt{g}}{\textbf{k}^2 a^4(4\mathscr{H}-a_5\mathscr{H}_g)} \left( \vphantom{\frac{1^2}{1^2}}{\delta_g}_{\textbf{k}} ( 
a_5\textbf{k}^2 + 2\kappa a^2V ) \right. \nonumber \\ &\left. + 4\textbf{k}^2\Psi_{\textbf{k}} + 2\kappa a^2  ( 2\textbf{k}^2 E_{\textbf{k}} V + 6V\Psi_{\textbf{k}} + \delta\phi_{\textbf{k}} V' ) \right. \nonumber \\ &\left. + 2\kappa \delta\phi_{\textbf{k}}' \phi_0' + 2\mathscr{H}(a_5{\delta_g'}_{\textbf{k}} + 2\textbf{k}^2E_{\textbf{k}}' + 6\Psi_{\textbf{k}}') \right. \nonumber \\ &\left. - 2a_5\mathscr{H}_g ( \textbf{k}^2E_{\textbf{k}}' + 3\Psi_{\textbf{k}}' ) + a_5{\delta_g}_{\textbf{k}}'' \vphantom{\frac{1^2}{1^2}} \right) .
\label{B_uv}
\end{align}
After simplification, three variables remain in the equations of motion, and they are linearly dependent on $(u_{\textbf{k}},v_{\textbf{k}},\Psi_{\textbf{k}})$ but the range of the system is $2$ and $\Psi$ eliminates, so the perturbations are finally expressed in terms of these three variables as follows.
\begin{equation}
    \delta \phi_{\textbf{k}} = a^{-1}u_{\textbf{k}} - \frac{\phi_0'}{\mathscr{H}}\Psi_{\textbf{k}} ,
\end{equation}
\begin{align}
    {\delta_g}_{\textbf{k}} = &\frac{2}{a}\sqrt{\frac{\kappa}{a_5}} v_{\textbf{k}} - \frac{8\mathscr{H}}{a_5\mathscr{H}_g-4\mathscr{H}} \left( \frac{a_5}{8}\frac{\mathscr{H}_g^2}{\mathscr{H}^2} - \frac{1}{2}\frac{\mathscr{H}_g}{\mathscr{H}} \right) \Psi_{\textbf{k}} ,
\end{align}
and
\begin{align}
    \textbf{k}^2 E_{\textbf{k}} &= \sqrt{\frac{\kappa}{a_5}}\frac{a_5\mathscr{H}_g-4\mathscr{H}}{4a\mathscr{H}}v_{\textbf{k}} + \frac{\kappa \phi_0'}{2a\mathscr{H}} u_{\textbf{k}} \nonumber \\ &- \frac{\Psi_{\textbf{k}}'}{\mathscr{H}} + \left(\frac{\mathscr{H}'}{\mathscr{H}^2} + \frac{1}{2}\frac{\mathscr{H}_g}{\mathscr{H}} - 4\right) \Psi_{\textbf{k}} .
\end{align}
Substituting these variables into (\ref{B_uv}), we finally obtain $B_{\textbf{k}}$ in terms of $(u,v)$ and $\Psi$. Since we still have one gauge freedom, we can simplify the expressions by fixing the gauge, being $\Psi_{\textbf{k}} = 0$ the simplest gauge choice. As a matter of fact,  other choices would require to solve differential equations.

Using \eqref{backHconf}, \eqref{defsigma} and \eqref{eq0iEBgauge},   we find that the relation between the curvature perturbation (\ref{zetadef}) and the Mukhanov-Sasaki variable changes with respect to GR
\begin{equation}
    \zeta_{\textbf{k}} = \left( 1 - \frac{a_5}{8}\frac{\mathscr{H}_g^2}{\mathscr{H}^2 - \mathscr{H}'} \right)\frac{{u}_{\textbf{k}}}{z} + \frac{\sqrt{\kappa a_5}\mathscr{H}_g \mathscr{H}}{4(\mathscr{H}^2 - \mathscr{H}')} \frac{{v}_\textbf{k}}{a} .\label{zetaTDiff}
\end{equation}
As a test of consistency, if $a_5 \rightarrow 0$,
the action in \eqref{gaugeinv_action} takes the usual
GR form
\begin{equation}
    S^{(2)}_{\textbf{k}} \rightarrow \int \dd\eta \left( u'_{\textbf{k}} u'_{-\textbf{k}} - \left( k^2 - \frac{z''}{z} \right) u_{\textbf{k}} u_{-\textbf{k}} \right) ,
\end{equation}
since the $v$ field vanishes and  $m_u^2\rightarrow  -z''/z$ because the Hamiltonian constraints is recovered in this limit. In addition, the curvature perturbation also takes the usual GR expression 
\begin{equation}
\zeta_{\textbf{k}} = \frac{{u}_{\textbf{k}}}{z} \; .\label{zetagr}
\end{equation}

\subsection{GR background solution}

When the background is that of General Relativity, that is $\mathscr{H}_g = 0$, we recover the Hamiltonian constraint, and
\begin{equation}
    m_u^2 = - \frac{z''}{z} \; ,
\end{equation}
\begin{equation}
    m_v^2 = - (\mathscr{H}' + \mathscr{H}^2) ,
\end{equation}
\begin{align}
     \lambda_{uv} = 0 .
\end{align}
Thus, both modes are decoupled. The usual Mukhanov $u$ variable satisfies the same equation as in GR
\begin{equation}
    u_{\textbf{k}}'' + \left( k^2 - \frac{1}{\eta^2}\left( \nu^2 - \frac{1}{4} \right) \right) u_{\textbf{k}} = 0 ,
\end{equation}
where the $\nu$ index takes the usual expression in terms of the slow-roll parameters
\begin{equation}
    \nu = \frac{3}{2} + 2\epsilon - \delta .\label{nuGR}
\end{equation}
The general solution can be written in term of Hankel functions as
\begin{equation}
    u_\textbf{k}(\eta) = C_{\textbf{k}1} \sqrt{-\eta} H_{\nu}^{(1)} (-k\eta) + C_{\textbf{k}2}\sqrt{-\eta}H_\nu^{(2)}(-k\eta) .\label{Hankel}
\end{equation}
The set of modes corresponding to the Bunch-Davies vaccum is thus given by
\begin{equation}
    u_\textbf{k}(\eta) = \frac{\sqrt{\pi}}{2\sqrt{kV}}e^{i\left(\nu+\frac{1}{2}\right)\frac{\pi}{2}}\sqrt{-k\eta} H_{\nu}^{(1)} (-k\eta) ,
\end{equation}
which in the super-Hubble regime, to first order in the slow-roll approximation reads
\begin{equation}
    \vert u_\textbf{k}(\eta)\vert = \frac{1}{\sqrt{2kV}}\left(\frac{k}{aH}\right)^{\frac{1}{2}-\nu} ,
\end{equation}
with $aH=\mathscr{H}$. Since the curvature perturbation is given in this case by the standard expression \eqref{zetagr}, the corresponding primordial  power spectrum on super-Hubble scales reads
\begin{align}
    P_\zeta(k,\eta)&=\frac{P_u(k,\eta)}{z^2}=\frac{k^3V\vert u_\textbf{k}(\eta)\vert^2}{2\pi^2z^2} \nonumber \\
    &= \frac{\kappa}{2\epsilon}\left(\frac{H}{2\pi}\right)^2\left(\frac{k}{aH}\right)^{n_s-1} ,
\end{align}
where the spectral index reads
\begin{align}
    n_s=1-4\epsilon+2\delta .
\end{align}
Similarly, for the $v$ perturbation, the corresponding equation of motion
for the Fourier modes reads
\begin{align}
    v_{\textbf{k}}'' + (\textbf{k}^2 - \mathscr{H}' - \mathscr{H}^2)v_{\textbf{k}} = 0 ,\label{flatBox}
\end{align}
which as expected agrees with the mode equation of a minimally coupled scalar fields or that of the transverse-traceless tensor perturbations. Thus, in the slow-roll approximation we can write
\begin{equation}
    v_{\textbf{k}}'' + \left[ \textbf{k}^2 - \frac{1}{\eta^2}\left( \mu^2 - \frac{1}{4} \right) \right] v_{\textbf{k}} = 0 ,
\end{equation}
where $\mu$ is the spectral index for $v_{\textbf{k}}$
\begin{equation}
    \mu = \frac{3}{2} + \epsilon  .\label{muGR}
\end{equation}
Note that this index is equal to those of the gravitational waves, as these behave as scalars. 
\begin{equation}
    v_\textbf{k}(\eta) = C_{\textbf{k}1} \sqrt{-\eta} H_{\mu}^{(1)} (-\textbf{k}\eta) + C_{\textbf{k}2}\sqrt{-\eta}H_\mu^{(2)}(-\textbf{k}\eta) .
\end{equation}
The general solution in terms of Hankel function takes the same form a \eqref{Hankel} simply replacing the index $\nu$ by $\mu$. Notice, that in the super-Hubble regime, the solutions can be written as
\begin{equation}
    v_\textbf{k}(\eta) = D_{\textbf{k}1}\, a + D_{\textbf{k}2}\,a^{-(2-\epsilon)} ,
\end{equation}
so that at late times $v_k/a$ is constant.

For GR solutions with $\mathscr{H}_g=0$, the Hamiltonian constraint implies
\begin{equation}
    - \left( \frac{\mathcal{H}'}{\mathcal{H}^2} + \frac{\kappa \phi_0^{'2}}{2\mathcal{H}^2} \right) = 3 ,
\end{equation}
so that using \eqref{sigmavar}, \eqref{Bconstraint} and \eqref{vdef},  we can write the metric determinant perturbation in terms of $v_k$ as
\begin{equation}
  {\delta_g}_{\textbf{k}}  = \frac{2}{a}\sqrt{\frac{\kappa}{a_5}}  v_{\textbf{k}} .
\end{equation}
Notice that $\delta_g$ is a gauge invariant quantity for $\mathscr{H}_g = 0$ which is constant on super-Hubble scales. 

Thus, we can finally write the primordial power spectrum of metric determinant perturbations as
\begin{align}
    P_g(k,\eta)&=\frac{4\kappa P_v(k,\eta)}{a_5a^2}=\frac{4\kappa k^3V\vert v_\textbf{k}(\eta)\vert^2}{2\pi^2a_5a^2} \nonumber \\
    &= \frac{4\kappa}{a_5}\left(\frac{H}{2\pi}\right)^2\left(\frac{k}{aH}\right)^{n_g} ,
\end{align}
where the spectral index reads
\begin{align}
    n_g=-2\epsilon .
\end{align}
Notice that the evolution of the tensor modes is not affected by the TDiff term since $\delta T^i_{g\;j}$ in \eqref{dTij} does not include anisotropic stresses. Thus, the primordial spectrum of tensor modes takes the usual 
expression in GR
\begin{align}
    P_T(k,\eta)&=8\kappa\left(\frac{H}{2\pi}\right)^2\left(\frac{k}{aH}\right)^{n_T} ,
\end{align}
with 
\begin{align}
    n_T=-2\epsilon .
\end{align}
which, as expected, agrees with the metric determinant spectral index $n_g$ in this case. 

\subsection{Tracker solution}

For the tracker background  solution in \eqref{Hinfltrack}, we find that the masses and couplings are to first
order in the slow-roll approximation
\begin{equation}
    m_u^2 =- \frac{z''}{z} \; ,\label{Umasstrack}
\end{equation}
\begin{equation}
    m_v^2 =  -(\mathscr{H}' + \mathscr{H}^2) + 6\epsilon \mathscr{H}^2 ,\label{Vmasstrack}
\end{equation}
\begin{equation}
    \lambda_{uv} = 0 .
    \label{couplingtrack}
\end{equation}
We see that to this order the two modes are decoupled, the  $u_\textbf{k}$ mass agrees with the GR expression whereas the $v_\textbf{k}$ mass is modified. On the other hand, the corresponding indices in the Bessel equations are 
\begin{equation}
    \nu = \frac{3}{2} + 2\epsilon - \delta  ,
\end{equation}
which, as mentioned before, agrees with the GR expression in   \eqref{nuGR} and
\begin{equation}
    \mu = \frac{3}{2} - \epsilon ,
\end{equation}
which is however modified with respect to the GR background case in \eqref{muGR}.

The super-Hubble solutions are 
\begin{align}
    u_\textbf{k} &= c_1 \eta^{ - 1 - 2\epsilon + \delta } + c_2 \eta^{2 + 2\epsilon - \delta} ,\\ v_\textbf{k} &= c_3 \eta^{ 2 - \epsilon } + c_4 \eta^{ - 1 + \epsilon } .
\end{align}
Using \eqref{zetaTDiff} in the tracker background
\begin{align}
    \zeta_\textbf{k} = \left( 1 - 2a_5\epsilon \right)\frac{u_\textbf{k}}{z} + \sqrt{\kappa a_5} \frac{v_\textbf{k}}{a} ,\label{zetatrack}
\end{align}
and using \eqref{zp},\eqref{zpp} we find that
\begin{align}
    u_{z\textbf{k}}&=\frac{u_\textbf{k}}{z} = \bar c_1 + \bar c_2 \eta^{3 + 4 \epsilon - 2 \delta} ,\\ \bar v_\textbf{k}&= \frac{v_\textbf{k}}{a} = \bar c_3 \eta^{ 3 } + \bar c_4 \eta^{2\epsilon} ,
\end{align} then
\begin{align}
    \zeta_\textbf{k} = (1-2a_5\epsilon)&\left( \bar c_1 + \bar c_2 \eta^{3+4\epsilon - 2\delta} \right) \nonumber \\ + \sqrt{\kappa a_5}&\left( \bar c_3\eta^3 + \bar c_4\eta^{2\epsilon} \right) .
\end{align}

The spectrum of the curvature perturbation is thus  in this case 
\begin{equation}
    P_\zeta (k,\eta) = \left( 1-2a_5\epsilon \right)^2 P_{u_z}(k,\eta) + \kappa a_5 P_{\bar{v}}(k,\eta) ,
\end{equation}
where the expressions for $P_u$ and $P_v$ are
\begin{align}
    P_{u_z}(k,\eta) &= \frac{\kappa}{2\epsilon}\left(\frac{H}{2\pi}\right)^2\left(\frac{k}{aH}\right)^{n_s-1} ,\\ P_{\bar{v}}(k,\eta) &= \left( \frac{H}{2\pi} \right)^2 \left( \frac{k}{aH} \right)^{n_v} ,
\end{align}
with the corresponding spectral indices given by
\begin{align}
    n_s &= 1 -4 \epsilon + 2 \delta ,\\ n_v &= 2\epsilon .
\end{align}
Notice that the $P_{u_z}$ spectral index is the same as in the  GR case, whereas the  $P_{\bar{v}}$ changes sign. Then, the expression for $P_\zeta$ is given by \eqref{zetatrack}
\begin{align}
    P_\zeta (k,\eta) = P_\zeta^{GR}(k,\eta) \left[ 1 + 2 a_5 \epsilon \left(  \left( \frac{k}{aH} \right)^{6\epsilon - 2\delta} - 1 \right) \right]  ,
\end{align}
and, to leading order in the slow-roll approximation, we in fact
recover the standard GR expression 
\begin{align}
    P_\zeta (k,\eta) = P_\zeta^{GR}(k,\eta) + \mathcal{O}(\epsilon) .
\end{align}

\section{Conclusions and prospects}

In this work we have developed the theory of cosmological perturbations for TDiff gravity. TDiff gravity is a stable class of gravity theories 
which are invariant under the subgroup of transverse diffeomorphisms.  
Although in general these theories propagate an additional TDiff scalar graviton, 
they are compatible with local gravity experiments so that they are
viable extensions of GR. 
The theory contains a constant of motion associated with the TDiff symmetry and can be written in a fully Diff invariant way as standard GR supplemented with a scalar field  with an exponential potential whose scale is precisely set by the global degree of freedom associated with the mentioned constant of motion. This is  similar in nature to the appearance of the cosmological constant in unimodular gravity \cite{Henneaux:1989zc}. 

From the metric perturbations point of view, the fact that the TDiff symmetry has one less gauge freedom  lets us build one more (TDiff) gauge invariant metric potential.  We have analyzed the evolution of the perturbations in two main scenarios. On one hand, when the extra scalar degree of 
freedom is not excited at the background level, we find that the theory reduces to GR both at the background and perturbations levels. On the other hand, in the tracker regime in which the extra scalar degree of freedom tracks the dominant matter component, we find that, in general, 
perturbations contain two adiabatic and two isocurvature modes. We find that the super-Hubble modes are dominated by the adiabatic standard GR modes, while sub-Hubble modes have a modified evolution. In particular, the growth of the non-relativistic matter density contrast is modified for $a_5 \neq 0$, which means that dark matter clustering is affected in this kind of theories. Moreover, for radiation domination, although the metric potential can be affected by the new scalar graviton perturbations, the radiation density contrast evolves as in GR at late times. It is remarkable that in this tracker regime, the theory has only one additional parameter $a_5$ compared to $\Lambda$CDM as the scalar field energy density is fixed by the tracker condition.

Finally, in the inflationary epoch we can write a modified Mukhanov-Sasaki action with an additional curvaton-like field corresponding to the new scalar TDiff mode, which in principle can affect the primordial curvature perturbation spectrum. However, we find that in  the tracker regime, the primordial spectra are unaffected at first order in the slow-roll approximation. 

The study of the model perturbations performed in this work paves the way for a deeper analysis of its observational implications. Modifications to the metric potentials could affect the temperature and polarization fluctuations of the CMB. In addition, the suppression in the clustering of non-relativistic matter will affect the growth function of matter perturbations. These effects provide distinctive signatures of the model which can be searched for in cosmological observations from CMB, galaxy catalogues and SNIa. 

\acknowledgements{A.G.B.M acknowledges support from Comunidad de Madrid PhD under contract CT2/25 PIPF-2024/TEC-34660. This work has been supported by the MICIN (Spain) Project No. PID2022-138263NB-I00 funded by MICIU/AEI/10.13039/501100011033 and by ERDF/EU. J.B.J. acknowledges support from grants PID2024-158938NB-I00 funded by MICIU/AEI/10.13039/ 501100011033 and by “ERDF A way of making Europe” and Project SA097P24.}


\appendix

\section{Symmetries and currents}

For the sake of generality, we will consider the following general TDiff action
\begin{align}
\mathcal{S}=\int\dd^4x\sqrt{g}\,F(\Gamma^2),
\end{align}
where $F$ is an arbitrary function of $\Gamma^2=g^{\mu\nu}\Gamma_\mu\Gamma_\nu$ with 
\begin{align}
\Gamma_\mu=\Gamma^\alpha{}_{\mu\alpha}=\frac{1}{2}\partial_\mu\ln g.
\end{align}
Under a general diffeomorphism parametrized by $\xi^\mu(x)$, the action transforms as
\begin{align}
    \delta_\xi\mathcal{S}&=\int\dd^4x\sqrt{g}\,\left[\left(-\frac12 g_{\mu\nu}F+F'\Gamma_\mu\Gamma_\nu\right)\delta g^{\mu\nu}\right. \nonumber \\
    &\left.+2F'\Gamma^\mu\delta\Gamma_\mu\right].
    \label{eq:deltaSA1}
\end{align}
Now we use that $\delta_\xi g^{\mu\nu}=-\nabla^\mu\xi^\nu-\nabla^\nu\xi^\mu$ and $\delta\Gamma_\mu=\nabla_\mu\nabla_\alpha\xi^\alpha$, as it corresponds to a connection. Let us recall that the variation of a connection does transform as a full Diff tensor so the Diff covariant derivatives make perfect sense in the variation of $\Gamma_\mu$. Something similar applies to $\ln g$. Although this quantity transforms as a TDiff scalar, its variation $\delta\ln g$  transforms as a full Diff scalar, which makes $\Gamma_\mu$ transform as a 1-form, as it should. Using these variations, we obtain
\begin{align}
    \delta_\xi\mathcal{S}=&\int\dd^4x\sqrt{g}\,\Big[\big(g_{\mu\nu}F-2F'\Gamma_\mu\Gamma_\nu\big)\nabla^\mu\xi^\nu\nonumber\\&+2F'\Gamma^\mu\nabla_\mu\nabla_\alpha\xi^\alpha\Big].
\end{align}
This variation contains a piece that describes the full Diff variation plus a piece that corresponds to the pure TDiff variation. These two pieces arise from the transformation of the determinant of the metric that is given by $\delta\ln g=\xi^\alpha\partial_\alpha\ln g+\partial_\alpha\xi^\alpha$ where the first term corresponds to the transformation of a Diff scalar and the second term describes the TDiff part. Thus, we can write the variation of the action as
\begin{align}
    \delta_\xi\mathcal{S}=(\delta_\xi\mathcal{S})_{\text{Diff}}+(\delta_\xi\mathcal{S})_{\text{TDiff}} ,
\end{align}
with
\begin{align}
    (\delta_\xi\mathcal{S})_{\text{Diff}}=&\int\dd^4x\sqrt{g}\,\Big[\big(g_{\mu\nu}F-2F'\Gamma_\mu\Gamma_\nu\big)\nabla^\mu\xi^\nu\nonumber\\&+2F'\Gamma^\mu\partial_\mu\Big(\xi^\alpha\Gamma_\alpha\Big)\Big],\\
     (\delta_\xi\mathcal{S})_{\text{TDiff}}=&2\int\dd^4x\sqrt{g}\,F'\Gamma^\mu\partial_\mu\partial_\alpha\xi^\alpha.
\end{align}
If we integrate by parts in $(\delta_\xi\mathcal{S})_{\text{Diff}}$ we obtain,
the following expression
\begin{align}
    (\delta_\xi\mathcal{S})_{\text{Diff}}=&\int\dd^4x\sqrt{g}\,\Big[\nabla^\mu\big(2F'\Gamma_\mu\Gamma_\nu-g_{\mu\nu}F\big)\nonumber\\-&\frac{2}{\sqrt{g}}\partial_\mu\Big(\sqrt{g}F'\Gamma^\mu\Big)\Gamma_\nu\Big]\xi^\nu+\int\dd^4x\partial_\mu\Big(\sqrt{g}F\xi^\mu\Big).
   \label{eq:deltaSDiff} 
\end{align}
The first term proportional to $\xi^\nu$ can be recognised as the Bianchi identity associated to full Diffs for the piece of $\ln g$ that transforms as a scalar so we have the identity
\begin{align}
\nabla^\mu\big(2F'\Gamma_\mu\Gamma_\nu-g_{\mu\nu}F\big)-\frac{2}{\sqrt{g}}\partial_\mu\Big(\sqrt{g}F'\Gamma^\mu\Big)\Gamma_\nu\equiv0,
\end{align}
as can be checked by direct computation. This is the equivalent of the identity $\nabla^\mu T_{\mu\nu}-\tfrac{\delta\mS[\phi]}{\delta\phi}\partial_\nu\phi\equiv0$ for a scalar field. Thus, the total variation of the action can be written as
\begin{equation}
    \delta_\xi\mathcal{S}=\int\dd^4x\,\Big[\partial_\mu\big(\sqrt{g} F \xi^\mu\big)+2\sqrt{g} F'\Gamma^\mu\partial_\mu\partial_\alpha\xi^\alpha\Big].
    \label{eq:deltaS}
\end{equation}
The first term is the usual total derivative variation that arises in Diff-invariant theories, while the second term is generated from the non-Diff invariant variation of the action. This last term vanishes for TDiff transformations with $\partial_\alpha\xi^\alpha=0$ that correspond to a gauge symmetry and, hence, they will give rise to the corresponding Bianchi identities. 

More interesting is the global GL(4,$\mathbb{R})$ symmetry that can be parametrized with $\xi^\mu=A^\mu{}_\nu x^\nu$. This transformation also changes the action by a total derivative.  
Since the TDiff transformations can be parametrized by $\xi^\alpha=\partial_{\nu}\xi^{[\alpha\nu]}$, the bulk Bianchi identity is the trivial identity
\begin{equation}
   \partial_{[\nu}\partial_{\alpha]}\partial_\mu\big(\sqrt{g} F'\Gamma^\mu\big)=0,
\end{equation}
that is obtained by choosing a gauge parameter that vanishes on the boundary.

\section{Linear perturbations}
\label{AppendixA}

The Christoffel symbols can be separated in a background part and a perturbation

\begin{equation}
    \Gamma^\rho_{\mu \nu} = \Gamma^{(0)\rho}_{\mu \nu} + \delta \Gamma^{\rho}_{\mu \nu} .
\end{equation}
In coordinate time, the non-zero Christoffel symbols are
\begin{equation}
    \Gamma^{(0)0}_{00} = \frac{1}{2}\mathcal{H}_g - 3\mathcal{H} ,
\end{equation}
\begin{equation}
    \Gamma^{(0)i}_{0j} = \Gamma^{(0)i}_{j0} = \mathcal{H} \delta^i_{\; j} ,
\end{equation}
\begin{equation}
    \Gamma^{(0)0}_{ij} = \frac{a^8}{g}\mathcal{H} \delta_{ij} ,
\end{equation}
\begin{equation}
    \Gamma^{(0)\lambda}_{\lambda 0} = \Gamma^{(0)\lambda}_{0 \lambda} = \frac{1}{2}\mathcal{H}_g ,
\end{equation}
\begin{equation}
    \delta \Gamma^0_{00} = \dot \Phi  ,
\end{equation}
\begin{equation}
    \delta \Gamma^{0}_{0i} = \delta \Gamma^{0}_{i0} = \Phi_{,i} + \frac{a^8}{g}\mathcal{H}B_{,i} \; ,
\end{equation}
\begin{align}
    \delta \Gamma^0_{ij} &= - 2 \frac{a^8}{g}\mathcal{H}\Phi \delta_{ij} - \frac{a^8}{g}B_{,ij} \nonumber \\ &- 2 \frac{a^8}{g}\mathcal{H}\left( \Psi \delta_{ij} - E_{,ij} \right) - \frac{a^8}{g}\left( \dot \Psi \delta_{ij} - \dot{E}_{,ij} \right) ,
\end{align}

\begin{align}
    \delta \Gamma^i_{00} = \dot B_{,i} + \frac{g}{a^8}\Phi_{,i} - \frac{1}{2}\left( \mathcal{H}_g - 10\mathcal{H}  \right)B_{,i} \; ,
\end{align}

\begin{equation}
    \delta \Gamma^i_{j0} = \delta \Gamma^i_{0j} = \dot{E}_{,ij} - \dot\Psi \delta_{ij} ,
\end{equation}

\begin{align}
    \delta \Gamma^i_{jk} =  \Psi_{,i}\delta_{jk} - \Psi_{,j}\delta_{ki} - \Psi_{,k}\delta_{ij} \nonumber \\ - \frac{a^8}{g}\mathcal{H} B_{,i} \delta_{jk} + E_{,ijk} .
\end{align}

The Einstein tensor in coordinate time
\begin{align}
    \delta G^0_{\phantom{a}0} &= \frac{a^6}{g} \left( 2\mathcal{H} \nabla^2 (\dot{E} - B) + 2\frac{g}{a^8}\nabla^2 \Psi 
\right. \nonumber \\ &\left. - 18\mathcal{H}^2 \Psi - 3\mathcal{H}^2 \delta_g + 6 \mathcal{H}^2 \nabla^2 E - 6\mathcal{H}\dot{\Psi} \right) ,
    \label{deltaG00}
\end{align}
\begin{align}
    \delta G^0_{\phantom{a}i} &= \frac{a^6 \mathcal{H}}{g}\partial_i\left( 2\frac{\dot{\Psi}}{\mathcal{H}} + 6\Psi + \delta_g - 2\nabla^2 E \right) ,
    \label{deltaG0i}
\end{align}
\begin{align}
\delta G^{i}_{\phantom{a}0} &= \frac{\mathcal{H}}{a^2} \partial_i \left( 2\nabla^2 E - 2\frac{\dot{\Psi}}{\mathcal{H}} - 6\Psi - \delta_g \right) \nonumber \\ &+ 2\frac{a^6}{g}\left( \dot{\mathcal{H}} + 3\mathcal{H}^2 - \frac{1}{2}\mathcal{H}_g\mathcal{H} \right)\partial_i B \; ,
    \label{deltaGi0}
\end{align}
\begin{align}
    \delta G^i_{\phantom{a}j} &= \frac{a^6}{g} \left( \vphantom{\frac{a^2}{b^2}} \nabla^2 (\ddot{E} - \dot{B}) + 2\mathcal{H}\nabla^2 \dot{E} - \frac{g}{2a^8}\nabla^2 \delta_g \right. \nonumber \\ &+ \frac{1}{2}\left( 12\mathcal{H} - \mathcal{H}_g \right) \nabla^2 (\dot{E} - B)  + \frac{g}{a^8}\nabla^2(\nabla^2 E) \nonumber \\ &- 2\left(6\Psi + \delta_g - 2\nabla^2 E \right) \left(\dot{\mathcal{H}} + \frac{9}{2}\mathcal{H}^2 - \frac{1}{2}\mathcal{H}_g \mathcal{H} \right) \nonumber \\ &\left. - 2\left( \ddot{\Psi} + \frac{g}{a^8}\nabla^2 \Psi \right) -(18\mathcal{H} - \mathcal{H}_g)\dot{\Psi} - \mathcal{H} \dot{\delta}_g\vphantom{\frac{a^2}{b^2}} \right) \delta^i_{\phantom{a}j} \nonumber \\ &- \partial_i \partial_j \left( \vphantom{\frac{a^2}{b^2}} \frac{a^6}{g}(\ddot{E} - \dot{B}) + a^{-2}\nabla^2 E - 2a^{-2}\Psi \right. \nonumber \\ &\left. + 6\frac{a^6}{g}\left( \mathcal{H} - \frac{\mathcal{H}_g}{12} \right)(\dot{E} - B) - \frac{1}{2}a^{-2}\delta_g \right) .
    \label{deltaGij}
\end{align}
The $\delta \mathcal{M}^\mu_{\phantom{a}\nu}$ expression follows
\begin{align}
    \delta \mathcal{M}^0_{\phantom{A}0} &= -\frac{1}{2}\Box \delta_g - \frac{1}{2}\frac{\mathcal{H}_g a^6}{g} \nabla^2 (\dot{E} - B) \nonumber \\ &+ \frac{a^6}{2g}(6\Psi + \delta_g - 2\nabla^2 E)\left( \dot{\mathcal{H}}_g - \frac{\mathcal{H}_g^2}{4} + 6\mathcal{H}_g\mathcal{H} \right) \nonumber \\ &+ 3\frac{\mathcal{H}_g a^6}{g}\left( \dot{\Psi} - \frac{\nabla^2 \dot{E}}{6} \right) ,\label{deltaM00}
\end{align}
\begin{align}
    \delta \mathcal{M}^0_{\phantom{A}i} &= -\frac{a^6}{4g}\mathcal{H}_g \partial_i \delta_g ,\label{deltaM0i}
\end{align}
\begin{align}
    \delta \mathcal{M}^i_{\phantom{A}0} &= \frac{a^6}{4g}\mathcal{H}_g \partial_i \left( \mathcal{H}_g B + \frac{g}{a^8}\delta_g \right) ,\label{deltaMi0}
\end{align}
\begin{align}
   \delta \mathcal{M}^i_{\phantom{A}j} &= \delta \mathcal{M}^0_{\phantom{a}0} \delta^i_{\phantom{a}j} - \frac{3}{2}\frac{a^6}{g}\mathcal{H}_g^2 \left( \Psi - \frac{\nabla^2 E}{3} \right) \delta^i_{\phantom{a}j} \nonumber \\ &+ \frac{a^6}{4g}\mathcal{H}_g \left( 2\dot{\delta}_g - \mathcal{H}_g \delta_g \right) \delta^i_{\phantom{a}j} \; .\label{deltaMij}
\end{align} 

The expressions of the perturbation of the energy-momentum tensor follows, specifically in the coordinate time are
\begin{align}
    \delta T^0_{\; 0} &= \delta \rho ,\label{deltaT00}
\\ \nonumber
\\
    \delta T^0_{\; i} &= (\rho + p) \left( u^0 \delta u^i g_{ii} + (u^0)^2\delta g_{0i} \right) \nonumber \\ &= - \frac{a^8}{g}(\rho + p)(v^i + B_{,i}) ,\label{deltaT0i}
\\ \nonumber
\\
    \delta T^i_{\; 0} &= (\rho + p) \delta u^i u^0 g_{00} = v^i \left( \rho + p \right) ,\label{deltaTi0}
\\ \nonumber
\\
    \delta T^i_{\phantom{a} j} &= - \delta p \delta^i_{\; j} \; .\label{deltaTij}
\end{align}
In the case of a scalar field
\begin{align}
    \delta T^0_{\; 0} &= - \frac{a^6\Phi}{g}\dot\phi_0^{2} + \frac{a^6}{g}\dot\phi_0 \delta \dot{\phi} + V' \delta \phi ,\label{deltaT00phi}
\\ \nonumber
\\
    \delta T^0_{\; i} &= \frac{a^6 \dot{\phi_0}}{g} \partial_i \delta \phi \label{deltaT0iphi},
\\ \nonumber
\\
    \delta T^i_{\; 0} &= - \frac{a^6}{g}\dot{\phi}_0^{2} \partial_i B - \frac{\dot{\phi_0}}{a^2} \partial_i \phi \label{deltaTi0phi} \; ,
\\ \nonumber
\\
    \delta T^i_{\phantom{a} j} &= -  \delta^i_{\; j} \left( - \frac{a^6\Phi}{g}\dot{\phi}^{2}_0 + \frac{a^6}{g}\dot{\phi}_0 \delta \dot{\phi} - V' \delta\phi \right) \label{deltaTijphi} .
\end{align}
The perturbation of the divergence of the energy-momentum tensor is
\begin{align}
    \delta( \nabla_\mu T^\mu_{\; \; 0} ) &= \delta \dot \rho + (\rho + p)\partial_i v^i + 3 \mathcal{H}(\delta \rho + \delta p) \nonumber \\ &- (\rho + p)( 3\dot\Psi - \nabla^2 \dot E ) ,\label{deltanablaT0}
\\ \nonumber
\\
    \delta (\nabla_\mu T^\mu_{\; \; i}) &= - \partial_i \delta p - (\rho + p)\Phi_{,i} \nonumber \\ &- g^{-\frac{1}{2}}\partial_\tau \left( a^8 g^{-\frac{1}{2}}(\rho + p)(v^i + B_{,i}) \right)  \label{deltanablaTi}.
\end{align}
The equation of conservation of TDiff tensor is
\begin{align}
    \delta (\nabla_\mu \mathcal{M}^\mu_{\phantom{a}0}) &= - \frac{1}{2}\frac{\partial}{\partial\tau}(\Box \delta_g) + \frac{\mathcal{H}_g}{4a^2} \nabla^2 \delta_g - \frac{a^6}{8g}\mathcal{H}_g^2 \dot{\delta}_g \nonumber \\ &+ \frac{a^6}{2g}\dot{\mathcal{H}}_g \dot{\delta}_g + \frac{\mathcal{H}_g a^6}{2g} \left( 3\mathcal{H}\dot{\delta}_g - \nabla^2(\ddot{E}-\dot{B}) \right) \nonumber \\ &- \frac{a^6}{4g}\left( 2\dot{\mathcal{H}}_g + 12\mathcal{H}_g \mathcal{H} - \mathcal{H}_g^2 \right) \nabla^2 (\dot{E} - B) \nonumber \\ &+ \frac{3}{4}\frac{a^6}{g}\left( 2\dot{\mathcal{H}}_g + 12\mathcal{H}_g \mathcal{H} - \mathcal{H}_g^2 \right) (4\dot{\Psi} - \nabla^2 \dot{E}) \nonumber \\ &+ 3\frac{a^6}{g}\mathcal{H}_g\left( \ddot{\Psi} - \frac{\nabla^2 \ddot{E}}{6} \right) + \frac{a^6}{8g} ( 6\Psi + \delta_g \nonumber \\ &- 2\nabla^2 E) \left( 4\ddot{\mathcal{H}}_g + \left( 48\mathcal{H} - 6\mathcal{H}_g \right)\dot{\mathcal{H}}_g \right. \nonumber \\ &\left. + \left( 24\dot{\mathcal{H}} + 144\mathcal{H}^2 - 24\mathcal{H}\mathcal{H}_g + \mathcal{H}_g^2 \right)\mathcal{H}_g \right) ,
    \label{consM_0}
\\ \nonumber
\\
    \delta \nabla_\mu \mathcal{M}^\mu_{\phantom{a} i} &= \partial_i \left( - \frac{1}{2} \Box \delta_g +  
\frac{a^6}{4g}\mathcal{H}_g \dot{\delta}_g + \frac{a^6}{4g}\mathcal{H}_g^2 \Phi\right. \nonumber \\ &- \frac{a^6}{2g}\mathcal{H}_g \nabla^2 (\dot{E} - B) + 3\frac{a^6}{g}\mathcal{H}_g\left( \dot{\Psi} - \frac{\nabla^2 \dot{E}}{6} \right) \nonumber\\ &+ \frac{a^6}{g}\left( \frac{3}{2}\mathcal{H}_g\mathcal{H} + \frac{\dot{\mathcal{H}}_g}{4} - \frac{\mathcal{H}_g^2}{4} \right) \delta g \nonumber \\ &+ \frac{a^6}{g}\left( \frac{3}{4}\mathcal{H}_g^2 - \dot{\mathcal{H}}_g - 6\mathcal{H}_g\mathcal{H} \right)  \nabla^2 E \nonumber \\  &+ \left. 3\frac{a^6}{g}\left( 6\mathcal{H}\mathcal{H}_g  - \frac{3}{4}\mathcal{H}_g^2 + \dot{\mathcal{H}}_g \right) \Psi   \right) .
\label{consM_i}
\end{align}


\bibliographystyle{apsrev4-1}
\bibliography{bibliography}

@book{Weinberg:1972kfs,
    author = "Weinberg, Steven",
    title = "{Gravitation and Cosmology}: {Principles and Applications of the General Theory of Relativity}",
    isbn = "978-0-471-92567-5, 978-0-471-92567-5",
    publisher = "John Wiley and Sons",
    address = "New York",
    year = "1972"
}

@article{Chiba:2024iia,
    author = "Chiba, Takeshi and Houri, Tsuyoshi",
    title = "{Hidden symmetries of power-law inflation}",
    eprint = "2404.19162",
    archivePrefix = "arXiv",
    primaryClass = "gr-qc",
    doi = "10.1088/1361-6382/ad7185",
    journal = "Class. Quant. Grav.",
    volume = "41",
    number = "19",
    pages = "19LT01",
    year = "2024"
}

@article{Anber:2009qp,
    author = "Anber, Mohamed M. and Aydemir, Ufuk and Donoghue, John F.",
    title = "{Breaking Diffeomorphism Invariance and Tests for the Emergence of Gravity}",
    eprint = "0911.4123",
    archivePrefix = "arXiv",
    primaryClass = "gr-qc",
    doi = "10.1103/PhysRevD.81.084059",
    journal = "Phys. Rev. D",
    volume = "81",
    pages = "084059",
    year = "2010"
}

@article{Maroto:2023toq,
    author = "Maroto, Antonio L.",
    title = "{TDiff invariant field theories for cosmology}",
    eprint = "2301.05713",
    archivePrefix = "arXiv",
    primaryClass = "gr-qc",
    reportNumber = "IPARCOS-UCM-23-006",
    doi = "10.1088/1475-7516/2024/04/037",
    journal = "JCAP",
    volume = "04",
    pages = "037",
    year = "2024"
}

@article{Jaramillo-Garrido:2024tdv,
    author = "Jaramillo-Garrido, Dar\'\i{}o and Maroto, Antonio L. and Mart\'\i{}n-Moruno, Prado",
    title = "{Symmetry restoration in transverse diffeomorphism invariant scalar field theories}",
    eprint = "2402.17422",
    archivePrefix = "arXiv",
    primaryClass = "gr-qc",
    reportNumber = "IPARCOS-UCM-24-013",
    doi = "10.1103/PhysRevD.110.044009",
    journal = "Phys. Rev. D",
    volume = "110",
    number = "4",
    pages = "044009",
    year = "2024"
}

@article{deCruzPerez:2025ytd,
    author = "de Cruz P{\'e}rez, Javier and Maroto, Antonio L.",
    title = "{{\ensuremath{\Lambda}}CDM from broken diffeomorphisms}",
    eprint = "2504.02541",
    archivePrefix = "arXiv",
    primaryClass = "gr-qc",
    reportNumber = "IPARCOS-UCM-25-022",
    doi = "10.1103/rxnw-gvyd",
    journal = "Phys. Rev. D",
    volume = "111",
    number = "12",
    pages = "123555",
    year = "2025"
}

@article{BeltranJimenez:2025puw,
    author = "Beltr{\'a}n Jim{\'e}nez, Jose and Borislavov Vasilev, Teodor and Jaramillo-Garrido, Dar{\'\i}o and Maroto, Antonio L. and Mart{\'\i}n-Moruno, Prado",
    title = "{K-nonizing}",
    eprint = "2509.07715",
    archivePrefix = "arXiv",
    primaryClass = "gr-qc",
    reportNumber = "IPARCOS-UCM-25-044",
    doi = "10.1016/j.physletb.2025.140118",
    journal = "Phys. Lett. B",
    volume = "872",
    pages = "140118",
    year = "2026"
}

@article{Barcelo:2017tes,
    author = "Barcel{\'o}, Carlos and Carballo-Rubio, Ra{\'u}l and Garay, Luis J.",
    title = "{Weyl relativity: A novel approach to Weyl's ideas}",
    eprint = "1703.06355",
    archivePrefix = "arXiv",
    primaryClass = "gr-qc",
    doi = "10.1088/1475-7516/2017/06/014",
    journal = "JCAP",
    volume = "06",
    pages = "014",
    year = "2017"
}

@article{Carballo-Rubio:2022ofy,
    author = "Carballo-Rubio, Ra\'ul and Garay, Luis J. and Garc\'\i{}a-Moreno, Gerardo",
    title = "{Unimodular gravity vs general relativity: a status report}",
    eprint = "2207.08499",
    archivePrefix = "arXiv",
    primaryClass = "gr-qc",
    doi = "10.1088/1361-6382/aca386",
    journal = "Class. Quant. Grav.",
    volume = "39",
    number = "24",
    pages = "243001",
    year = "2022"
}

@article{Bello-Morales:2023btf,
    author = "Bello-Morales, Antonio G. and Maroto, Antonio L.",
    title = "{Cosmology in gravity models with broken diffeomorphisms}",
    eprint = "2308.00635",
    archivePrefix = "arXiv",
    primaryClass = "gr-qc",
    reportNumber = "IPARCOS-UCM-23-066",
    doi = "10.1103/PhysRevD.109.043506",
    journal = "Phys. Rev. D",
    volume = "109",
    number = "4",
    pages = "043506",
    year = "2024"
}

@article{Pirogov:2014lda,
    author = "Pirogov, Yu. F.",
    title = "{Scalar graviton as dark matter}",
    eprint = "1401.8191",
    archivePrefix = "arXiv",
    primaryClass = "gr-qc",
    doi = "10.1134/S1063778815030084",
    journal = "Phys. Atom. Nucl.",
    volume = "78",
    number = "4",
    pages = "528--531",
    year = "2015"
}

@article{bello2024class,
    author = "Bello-Morales, Antonio G. and Beltr{\'a}n Jim{\'e}nez, Jose and Jim{\'e}nez Cano, Alejandro and Koivisto, Tomi S. and Maroto, Antonio L.",
    title = "{A class of ghost-free theories in symmetric teleparallel geometry}",
    eprint = "2406.19355",
    archivePrefix = "arXiv",
    primaryClass = "gr-qc",
    doi = "10.1007/JHEP12(2024)146",
    journal = "JHEP",
    volume = "12",
    pages = "146",
    year = "2024"
}

@article{Unruh:1988in,
    author = "Unruh, W. G.",
    title = "{A Unimodular Theory of Canonical Quantum Gravity}",
    reportNumber = "NSF-ITP-88-169",
    doi = "10.1103/PhysRevD.40.1048",
    journal = "Phys. Rev. D",
    volume = "40",
    pages = "1048",
    year = "1989"
}

@article{Alvarez:2005iy,
    author = "Alvarez, Enrique",
    title = "{Can one tell Einstein's unimodular theory from Einstein's general relativity?}",
    eprint = "hep-th/0501146",
    archivePrefix = "arXiv",
    reportNumber = "IFT-UAM-CSIC-05-01",
    doi = "10.1088/1126-6708/2005/03/002",
    journal = "JHEP",
    volume = "03",
    pages = "002",
    year = "2005"
}

@article{Ellis:2010uc,
    author = "Ellis, George F. R. and van Elst, Henk and Murugan, Jeff and Uzan, Jean-Philippe",
    title = "{On the Trace-Free Einstein Equations as a Viable Alternative to General Relativity}",
    eprint = "1008.1196",
    archivePrefix = "arXiv",
    primaryClass = "gr-qc",
    doi = "10.1088/0264-9381/28/22/225007",
    journal = "Class. Quant. Grav.",
    volume = "28",
    pages = "225007",
    year = "2011"
}

@article{copeland1998exponential,
    author = "Copeland, Edmund J. and Liddle, Andrew R and Wands, David",
    title = "{Exponential potentials and cosmological scaling solutions}",
    eprint = "gr-qc/9711068",
    archivePrefix = "arXiv",
    reportNumber = "SUSX-TH-97-022, SUSSEX-AST-97-11-1, PU-RCG-97-20",
    doi = "10.1103/PhysRevD.57.4686",
    journal = "Phys. Rev. D",
    volume = "57",
    pages = "4686--4690",
    year = "1998"
}

@article{malquarti2002perturbationscalar,
    author = "Malquarti, Michael and Liddle, Andrew R.",
    title = "{Evolution of large scale perturbations in quintessence models}",
    eprint = "astro-ph/0208562",
    archivePrefix = "arXiv",
    doi = "10.1103/PhysRevD.66.123506",
    journal = "Phys. Rev. D",
    volume = "66",
    pages = "123506",
    year = "2002"
}

@article{bartolo2004perturbations,
    author = "Bartolo, Nicola and Corasaniti, Pier Stefano and Liddle, Andrew R. and Malquarti, Michael",
    title = "{Perturbations in cosmologies with a scalar field and a perfect fluid}",
    eprint = "astro-ph/0311503",
    archivePrefix = "arXiv",
    doi = "10.1103/PhysRevD.70.043532",
    journal = "Phys. Rev. D",
    volume = "70",
    pages = "043532",
    year = "2004"
}

@article{Mukhanov:1990me,
    author = "Mukhanov, Viatcheslav F. and Feldman, H. A. and Brandenberger, Robert H.",
    title = "{Theory of cosmological perturbations. Part 1. Classical perturbations. Part 2. Quantum theory of perturbations. Part 3. Extensions}",
    reportNumber = "BROWN-HET-796, BROWN-HET-800, BROWN-HET-780",
    doi = "10.1016/0370-1573(92)90044-Z",
    journal = "Phys. Rept.",
    volume = "215",
    pages = "203--333",
    year = "1992"
}

@article{Scherrer:2004au,
    author = "Scherrer, Robert J.",
    title = "{Purely kinetic k-essence as unified dark matter}",
    eprint = "astro-ph/0402316",
    archivePrefix = "arXiv",
    doi = "10.1103/PhysRevLett.93.011301",
    journal = "Phys. Rev. Lett.",
    volume = "93",
    pages = "011301",
    year = "2004"
}

@article{Alvarez:2007nn,
    author = "Alvarez, Enrique and Faedo, Anton F.",
    title = "{Unimodular cosmology and the weight of energy}",
    eprint = "hep-th/0702184",
    archivePrefix = "arXiv",
    reportNumber = "IFT-UAM-CSIC-07-05",
    doi = "10.1103/PhysRevD.76.064013",
    journal = "Phys. Rev. D",
    volume = "76",
    pages = "064013",
    year = "2007"
}

@article{Einstein:1919gv,
    author = "Einstein, Albert",
    title = "{Spielen Gravitationsfelder im Aufbau der materiellen Elementarteilchen eine wesentliche Rolle?}",
    journal = "Sitzungsber. Preuss. Akad. Wiss. Berlin (Math. Phys. )",
    volume = "1919",
    pages = "349--356",
    year = "1919"
}

@article{vanderBij:1981ym,
    author = "van der Bij, J. J. and van Dam, H. and Ng, Yee Jack",
    title = "{The Exchange of Massless Spin Two Particles}",
    reportNumber = "PRINT-81-0733",
    doi = "10.1016/0378-4371(82)90247-3",
    journal = "Physica A",
    volume = "116",
    pages = "307--320",
    year = "1982"
}

@article{Alvarez:2006uu,
    author = "Alvarez, E. and Blas, D. and Garriga, J. and Verdaguer, E.",
    title = "{Transverse Fierz-Pauli symmetry}",
    eprint = "hep-th/0606019",
    archivePrefix = "arXiv",
    reportNumber = "IFT-UAM-CSIC-05-43",
    doi = "10.1016/j.nuclphysb.2006.08.003",
    journal = "Nucl. Phys. B",
    volume = "756",
    pages = "148--170",
    year = "2006"
}

@article{Alvarez:2009ga,
    author = "Alvarez, Enrique and Faedo, Anton F. and Lopez-Villarejo, J. J.",
    title = "{Transverse gravity versus observations}",
    eprint = "0904.3298",
    archivePrefix = "arXiv",
    primaryClass = "hep-th",
    reportNumber = "IFT-UAM-CSIC-09-23",
    doi = "10.1088/1475-7516/2009/07/002",
    journal = "JCAP",
    volume = "07",
    pages = "002",
    year = "2009"
}

@article{Lim:2010yk,
    author = "Lim, Eugene A. and Sawicki, Ignacy and Vikman, Alexander",
    title = "{Dust of Dark Energy}",
    eprint = "1003.5751",
    archivePrefix = "arXiv",
    primaryClass = "astro-ph.CO",
    doi = "10.1088/1475-7516/2010/05/012",
    journal = "JCAP",
    volume = "05",
    pages = "012",
    year = "2010"
}

@article{Sebastiani:2016ras,
    author = "Sebastiani, L. and Vagnozzi, S. and Myrzakulov, R.",
    title = "{Mimetic gravity: a review of recent developments and applications to cosmology and astrophysics}",
    eprint = "1612.08661",
    archivePrefix = "arXiv",
    primaryClass = "gr-qc",
    doi = "10.1155/2017/3156915",
    journal = "Adv. High Energy Phys.",
    volume = "2017",
    pages = "3156915",
    year = "2017"
}

@article{Henneaux:1989zc,
    author = "Henneaux, M. and Teitelboim, C.",
    title = "{The Cosmological Constant and General Covariance}",
    doi = "10.1016/0370-2693(89)91251-3",
    journal = "Phys. Lett. B",
    volume = "222",
    pages = "195--199",
    year = "1989"
}

@article{Kuchar:1991xd,
    author = "Kuchar, Karel V.",
    title = "{Does an unspecified cosmological constant solve the problem of time in quantum gravity?}",
    reportNumber = "BUTP-91-03-BERN",
    doi = "10.1103/PhysRevD.43.3332",
    journal = "Phys. Rev. D",
    volume = "43",
    pages = "3332--3344",
    year = "1991"
}

@article{Gao:2014nia,
    author = "Gao, Caixia and Brandenberger, Robert H. and Cai, Yifu and Chen, Pisin",
    title = "{Cosmological Perturbations in Unimodular Gravity}",
    eprint = "1405.1644",
    archivePrefix = "arXiv",
    primaryClass = "gr-qc",
    doi = "10.1088/1475-7516/2014/09/021",
    journal = "JCAP",
    volume = "09",
    pages = "021",
    year = "2014"
}

@article{Stewart:1974uz,
    author = "Stewart, J. M. and Walker, M.",
    title = "{Perturbations of spacetimes in general relativity}",
    doi = "10.1098/rspa.1974.0172",
    journal = "Proc. Roy. Soc. Lond. A",
    volume = "341",
    pages = "49--74",
    year = "1974"
}

@article{deCruzPerez:2026rvn,
    author = "de Cruz P{\'e}rez, Javier and Jaramillo-Garrido, Dar{\'\i}o and Maroto, Antonio L. and Mart{\'\i}n-Moruno, Prado",
    title = "{The silent dark sector: A field-theory approach to unified dark fluids with vanishing speed of sound}",
    eprint = "2607.19494",
    archivePrefix = "arXiv",
    primaryClass = "astro-ph.CO",
    reportNumber = "IPARCOS-UCM-26-039",
    doi = "10.1016/j.dark.2026.102512",
    journal = "Phys. Dark Univ.",
    volume = "54",
    pages = "102512",
    year = "2026"
}

@article{Maroto:2026ara,
    author = "Maroto, Antonio L. and Mart{\'\i}n-Moruno, Prado and Tessainer, Diego",
    title = "{Cosmological perturbations of TDiff fields}",
    eprint = "2605.18424",
    archivePrefix = "arXiv",
    primaryClass = "gr-qc",
    reportNumber = "IPARCOS-UCM-26-022",
    doi = "10.1016/j.dark.2026.102386",
    journal = "Phys. Dark Univ.",
    volume = "53",
    pages = "102386",
    year = "2026"
}

@article{Maroto:2025wtg,
    author = "Maroto, Antonio L. and Mart{\'\i}n-Moruno, Prado and Orbaneja-P{\'e}rez, Miguel",
    title = "{Inflation in theories with broken diffeomorphisms}",
    eprint = "2511.19353",
    archivePrefix = "arXiv",
    primaryClass = "gr-qc",
    reportNumber = "IPARCOS-UCM-25-063",
    doi = "10.1016/j.dark.2026.102301",
    journal = "Phys. Dark Univ.",
    volume = "52",
    pages = "102301",
    year = "2026"
}

@article{Maroto:2025bxy,
    author = "Maroto, Antonio L. and Mart{\'\i}n-Moruno, Prado and Tessainer, Diego",
    title = "{Multifield theories invariant under transverse diffeomorphisms: The mixed regime case}",
    eprint = "2507.16616",
    archivePrefix = "arXiv",
    primaryClass = "gr-qc",
    reportNumber = "IPARCOS-UCM-25-043",
    doi = "10.1103/jfdw-6t3w",
    journal = "Phys. Rev. D",
    volume = "113",
    number = "4",
    pages = "043533",
    year = "2026"
}

@article{Tessainer:2024ewm,
    author = "Tessainer, Diego and Maroto, Antonio L. and Mart{\'\i}n-Moruno, Prado",
    title = "{Multi-field TDiff theories for cosmology}",
    eprint = "2409.11991",
    archivePrefix = "arXiv",
    primaryClass = "gr-qc",
    reportNumber = "IPARCOS-UCM-24-042",
    doi = "10.1016/j.dark.2024.101769",
    journal = "Phys. Dark Univ.",
    volume = "47",
    pages = "101769",
    year = "2025"
}

@article{Maroto:2024roe,
    author = "Maroto, Antonio L. and Miravet, Alfredo D.",
    title = "{Cosmic magnetic fields invariant under transverse diffeomorphisms}",
    eprint = "2407.04647",
    archivePrefix = "arXiv",
    primaryClass = "astro-ph.CO",
    doi = "10.1103/PhysRevD.110.063530",
    journal = "Phys. Rev. D",
    volume = "110",
    number = "6",
    pages = "063530",
    year = "2024"
}

@article{Maroto:2024mkx,
    author = "Maroto, Antonio L. and Miravet, Alfredo D.",
    title = "{Transverse-diffeomorphism invariant gauge fields in cosmology}",
    eprint = "2402.18368",
    archivePrefix = "arXiv",
    primaryClass = "gr-qc",
    reportNumber = "IPARCOS-UCM-24-014",
    doi = "10.1103/PhysRevD.109.103504",
    journal = "Phys. Rev. D",
    volume = "109",
    number = "10",
    pages = "103504",
    year = "2024"
}

@article{Alonso-Lopez:2023hkx,
    author = "Alonso-L{\'o}pez, David and de Cruz P{\'e}rez, Javier and Maroto, Antonio L.",
    title = "{Unified transverse diffeomorphism invariant field theory for the dark sector}",
    eprint = "2311.16836",
    archivePrefix = "arXiv",
    primaryClass = "astro-ph.CO",
    reportNumber = "IPARCOS-UCM-23-130",
    doi = "10.1103/PhysRevD.109.023537",
    journal = "Phys. Rev. D",
    volume = "109",
    number = "2",
    pages = "023537",
    year = "2024"
}

@article{Jaramillo-Garrido:2023cor,
    author = "Jaramillo-Garrido, Dar{\'\i}o and Maroto, Antonio L. and Mart{\'\i}n-Moruno, Prado",
    title = "{TDiff in the dark: gravity with a scalar field invariant under transverse diffeomorphisms}",
    eprint = "2307.14861",
    archivePrefix = "arXiv",
    primaryClass = "gr-qc",
    reportNumber = "IPARCOS-UCM-23-064",
    doi = "10.1007/JHEP03(2024)084",
    journal = "JHEP",
    volume = "03",
    pages = "084",
    year = "2024"
}

@article{Ballesteros:2012kv,
    author = "Ballesteros, Guillermo and Bellazzini, Brando",
    title = "{Effective perfect fluids in cosmology}",
    eprint = "1210.1561",
    archivePrefix = "arXiv",
    primaryClass = "hep-th",
    doi = "10.1088/1475-7516/2013/04/001",
    journal = "JCAP",
    volume = "04",
    pages = "001",
    year = "2013"
}

@misc{Neutelings2021Penrose,
  author       = {Neutelings, Izaak},
  title        = {Penrose diagrams of {Minkowski} and {Schwarzschild} spacetime},
  year         = {2021},
  month        = sep,
  howpublished = {\url{https://tikz.net/relativity_penrose_diagram/}},
}

\end{document}